\documentclass{pas}

\usepackage{natbib}
\usepackage{multirow}
\usepackage[table]{xcolor}

\usepackage{aas_macros}

\begin{document}

\lefttitle{Publications of the Astronomical Society of Australia}
\righttitle{The NTP profile of the Perseus cluster}

\jnlPage{1}{4}
\jnlDoiYr{2026}
\doival{10.1017/pasa.xxxx.xx}

\articletitt{Research Paper}

\title{The non-thermal pressure profile of the Perseus cluster}

\author{\gn{Andrew} \sn{Sullivan}$^{1}$, \gn{Ross J.} \sn{Turner}$^{2}$, \gn{Martin A.} \sn{Bourne}$^{3,4}$, \gn{Chris} \sn{Power}$^{1}$ and \gn{Stanislav S.} \sn{Shabala}$^{2}$}

\affil{$^1$International Centre for Radio Astronomy Research, The University of Western Australia, 35 Stirling Highway, Crawley, 6009, Australia, \\
$^2$School of Natural Sciences, University of Tasmania, Private Bag 37, Hobart, 7001, Australia, \\
$^3$Centre for Astrophysics Research, Department of Physics, Astronomy and Mathematics, University of Hertfordshire, College Lane, Hatfield, AL10 9AB, UK \\
$^4$Kavli Institute for Cosmology, University of Cambridge, Madingley Road, Cambridge CB3 0HA, UK}

\corresp{A. Sullivan, Email: andrew.sullivan@icrar.org}


\history{(Received xx xx xxxx; revised xx xx xxxx; accepted xx xx xxxx)}

\defcitealias{XRISM_Perseus}{XRISM 2025}

\begin{abstract}
We predict the non-thermal pressure (NTP) within the Perseus cluster, driven by gravitational processes such as mergers and accretion, and AGN feedback due to jet outbursts and bubble heating. We compare our predictions to the recent XRISM observations of Perseus. On large scales, we find that gravitational processes are sufficient to reproduce the XRISM observations furthest from Perseus' core, within 133-258~kpc, where the NTP fraction begins rising steeply toward the virial radius. At intermediate scales, this profile reaches its floor, consistent with the minimum NTP fraction observed by XRISM within 55-94~kpc. Toward smaller scales, AGN feedback is required. We incorporate this by simulating jet outbursts using the properties of Perseus' North and South inner cavities, which each induce NTP in the intracluster medium. We average these results to capture the feedback from Perseus' two-sided AGN, corresponding to an average jet power of 8.7$^{+2}_{-0.4}\times 10^{37}$~W. For our modelling assumptions, this prediction is consistent with the NTP fraction observed by XRISM in the central 20~kpc, but provides insufficient NTP within 20-55~kpc. Cold fronts in Perseus' intracluster medium, prominent in the 20-55~kpc and 94-133~kpc XRISM bins, provide a plausible explanation for the elevated NTP observations in these regions. Higher-powered outbursts in Perseus' AGN history, currently depositing their energy as bubbles, could also explain the elevated observations within 20-55~kpc. We find an average coupling of 11-13$\%$ of the total outburst energy to the kinetic energy of the intracluster medium, in line with current hydrodynamical simulations.
\end{abstract}


\maketitle

\section{Introduction}

The Perseus cluster, the X-ray brightest galaxy cluster, has been the subject of several seminal observational studies over the past 25 years, following the continual improvement of X-ray satellite capabilities, from \textit{Chandra} \citep{Fabian2000, Fabian2003, Fabian2006} and XMM-\textit{Newton} \citep{Churazov2003, Churazov2004}, to \textit{Hitomi} \citep{Hitomi2016, Hitomi2018} and, most recently, the \textit{X-ray Imaging and Spectroscopy Mission} \citep[][]{XRISM_Perseus}, known as XRISM. These X-ray satellites have each successively probed Perseus' hot intracluster gas, with later missions measuring its kinematics with increasing precision toward its central X-ray bright region.

In its X-ray bright central core, Perseus' intracluster gas is influenced by energetic feedback events driven by its active galactic nucleus (AGN). In particular, Perseus' AGN is thought to have produced several jet outbursts during its recent history, as inferred from the various cavities seen in the X-ray emission \citep{Boehringer1993, Fabian2000, Churazov2000, Fabian2006}. Simulations of jets in Perseus-like environments predict that during these jet outbursts, some of their energy will be coupled kinetically to the surrounding atmosphere, generating non-thermal motions in the gas, such as turbulence and bulk flows \citep{BourneSijacki2017, BourneYang2023, Truong2024, Sotira2026}. These motions can manifest as non-thermal pressure (NTP hereafter), $p_\mathrm{nt}$, in the intracluster medium; this pressure is distinct from the thermal pressure, $p_\mathrm{th}$, sustained by the random thermal motion of the gas associated with its temperature. 

In the outskirts of clusters, high levels of NTP are consistently predicted in galaxy cluster simulations \citep{Rasia2006, Nagai2007, BennettSijacki2020, BennettSijacki2022}. This is thought to be predominantly generated by gravitational processes, such as dark matter accretion and mergers, which increase the fractional NTP support toward the virial radius \citep{Lau2009, Nelson2014}. In this region, NTP has only been indirectly inferred observationally. These constraints arise from interpreting X-ray surface brightness fluctuations in the intracluster medium \citep{Zhuravleva2014, Zhuravleva2015, Zhuravleva2018, Dupourque2023} or fitting a cluster's measured gas fraction to a calibrated gas fraction \citep{Eckert2019, Sarkar2025}. These indirect observational constraints support the trend predicted by simulations, that the fraction of NTP to total gas pressure, i.e. $\mathcal{F} \equiv p_\mathrm{nt}/p_\mathrm{gas}$, is an increasing function of halo radius. However, they generally infer lower values than the $\mathcal{F}\simeq 10$-$30\%$ predicted in the outer halo \citep{Nelson2014, Angelinelli2020}. The increase in fractional support at large radius is thought to be due to the dissipation timescale increasing further into the outer halo \citep{ShiKomatsu2014}. The NTP fraction at $r_{500}$, where X-ray cluster masses are generally measured, is responsible for the hydrostatic bias \citep{Eckert2019, EttoriEckert2022, Braspenning2024}, and is thus crucial for precise halo mass modelling on an individual cluster basis. 

XRISM has recently measured the NTP fraction in the central cores of several nearby clusters. These measurements range from relaxed clusters \citep[e.g., Abell 2029, with $\mathcal{F} \simeq 2\%$;][]{XRISM_Abell2029}, to active clusters hosting large radio jets \citep[e.g., Hydra-A, with $\mathcal{F} \simeq 4.5\%$;][]{XRISM_HydraA}. These observations suggest that active clusters (i.e. those recently or currently fuelling jet outbursts) have mildly elevated NTP fractions in their core. However, similar NTP fractions have been measured in non-active systems that instead may have experienced recent mergers \citep[e.g. Coma, with $\mathcal{F} \simeq 3\%$;][]{XRISM_Coma}, hinting at the complexity involved in disentangling sources of gas motion. Further, it is not entirely clear if, or over which timescales, AGN-induced gas turbulence will mix throughout the cluster's core, and whether the presence of active jets in a cluster should be expected to correlate with higher observed instantaneous NTP fractions. Moreover, the size of the core region resolved by these observations is likely important when disentangling possible AGN-induced NTP from that generated on larger scales.

The NTP fraction in the Perseus cluster was first measured by \textit{Hitomi}, which found $\mathcal{F}\simeq 2$-$7\%$ within its central 100~kpc \citep{Hitomi2016, Hitomi2018}. Following this observation, several simulation papers found that both AGN feedback and other drivers of turbulence (e.g. mergers) were needed to explain these observations \citep{BourneSijacki2017, Lau2017, Zuhone2018}. Recently, \textit{Hitomi}'s successor, XRISM, re-observed Perseus' core, and refined these observational constraints considerably: measuring $\mathcal{F}\simeq 4$-$6\%$ in the central 20~kpc, $\mathcal{F}\simeq 0$-$1\%$ within 55-94~kpc, and $\mathcal{F}\simeq 2$-$3\%$ around 179-258~kpc \citep[][hereafter \citetalias{XRISM_Perseus}]{XRISM_Perseus}. These results, \citetalias{XRISM_Perseus} suggest, are indicative of a double velocity cascade, driven by two separate energy injection mechanisms: one on large scales, due to mergers, and another, likely due to the AGN, responsible for feedback on small scales in the core. 

More recent work by \citet{Zhang2026} combined these original XRISM observations with additional spatially-resolved pointings extending beyond Perseus' AGN core. They found that the NTP fraction depends on both radius and azimuthal direction, highlighting the anisotropic nature of large-scale gas turbulence. Moreover, \citet{XRISM_Perseus_cold} recently found that, when using a model-dependent two-temperature reanalysis of the original XRISM observations, there is a cooler, kinematically distinct gas component in Perseus' core. This cooler component slightly reduces the observed NTP fraction of Perseus' hot gas phase, while not altering the overall trends presented in \citetalias{XRISM_Perseus}. Together, these results provide the first XRISM measurements of Perseus' gas kinematics, and strongly support AGN-driven turbulence in the cluster core, whilst also revealing large-scale gas motions beyond the core. 

Our recent work \citep{Sullivan2024, Sullivan2025} has focused on predicting the NTP fraction in clusters using analytic frameworks. In \citet{Sullivan2024}, we predicted the NTP fraction in the outskirts of a generalised analytical cluster, based on arguments related to the logarithmic entropy slope of its hot gas. In more recent work, \citet{Sullivan2025}, we built a semi-analytical model to predict a population-averaged NTP fraction profile in the core of an active cluster, by simulating jet outbursts generated from observed jet power and lifetime probability distributions \citep{Shabala2020, Quici2025}, and evolving the gas as a thermodynamic system subject to external heating from the jets. This previous work predicted that the average NTP fraction induced in the core is weakly correlated with the cluster's AGN activity, showing good agreement with the recent XRISM observations for typical AGN duty cycles.

In this current work, we apply the general ideas from \citet{Sullivan2024} and \citet{Sullivan2025} to predict the NTP fraction profile of the Perseus cluster, from its core to its outskirts. This work is motivated by the high-precision observational constraints available from \citetalias{XRISM_Perseus}, \citet{Zhang2026} and \citet{XRISM_Perseus_cold}. We outline our model in Section \ref{Section 2}, and present the resulting NTP fractions in Section \ref{Section 3}. Our conclusions are given in Section \ref{Section 4}. 

Throughout this paper, we assume a cosmology with $\Omega _\mathrm{m} = 0.3$, $\Omega_\Lambda = 0.7$, and $H_0 = 67.51$~km~s$^{-1}$~Mpc$^{-1}$ \citep{Planck2016}; we denote the Hubble parameter as $h \equiv H_0/100$~km~s$^{-1}$~Mpc$^{-1}$. For this cosmology, at Perseus' redshift of $z = 0.017284$ \citep{Hitomi2018}, 1 arcmin on the sky corresponds to 21.86~kpc.

\section{Modelling jet and bubble feedback}\label{Section 2}

We begin by presenting our model for predicting Perseus' NTP fraction in its core, induced by its AGN outbursts. In Section \ref{Section 2.1}, we describe the Perseus-like intracluster medium we assume in this work based on the literature. In Section \ref{Section 2.2}, we detail the approach used to model the energetics of AGN outbursts, of variable jet power and age, with the aid of semi-analytical evolutionary models. This allows us to calculate the kinetic energy coupled to the gas atmosphere, for a given outburst, as well as the resulting NTP fraction. Thereafter, in Section \ref{Section 2.3}, we use the available X-ray and radio information in the literature to estimate the power and age of Perseus' current outbursts, which can be used as inputs for our model. In Section \ref{Section 2.4}, we present empirical fits for the larger-scale gravitational turbulence in Perseus' outer halo. Finally, in Section \ref{Section 2.5}, we outline how to convert the resulting NTP fractions to X-ray weighted average values in each of the bins used by \citetalias{XRISM_Perseus}.

\subsection{The Perseus intracluster medium}\label{Section 2.1}

\subsubsection{Observed profiles}\label{Section 2.1.1}

We model the unperturbed state of Perseus' intracluster gas based on the spherically-symmetric fits from the literature of X-ray observations. We use the X-ray fits obtained by \citet{Churazov2003} and \citet{Urban2014}, which were combined to cover small and large scales by \citet{Abe2024}. They give the electron number density profile,
\begin{equation}\label{Perseus gas density}
    \frac{n_\mathrm{e}(r)}{\mathrm{m^{-3}}} = \frac{4.6\times 10^{4}}{\left[1 + \left(\frac{r}{57~\mathrm{kpc}}\right)^2\right]^{1.8}} + \frac{3.6\times 10^{3}}{\left[1 + \left(\frac{r}{278~\mathrm{kpc}}\right)^2\right]^{1.065}},
\end{equation}
and the gas temperature profile,
\begin{equation}\label{Perseus temperature}
\frac{T(r)}{\mathrm{keV}} = \frac{7\left[1 + \left(\frac{r}{73.8~\mathrm{kpc}}\right)^3\right]}{\left[2.3 + \left(\frac{r}{73.8~\mathrm{kpc}}\right)^3\right]\left[1 + \left(\frac{r}{1600~\mathrm{kpc}}\right)^{1.7}\right]}.
\end{equation}
We convert to an intracluster gas density profile, $\rho_\mathrm{gas}(r)$, by assuming a mean molecular weight of electrons of $\mu_\mathrm{e}=1.15$. We also use these profiles to calculate the thermal pressure profile of the ICM, $p_\mathrm{th}(r)$, using the ideal gas law. 

While we assume this analytical cluster environment hereafter, we note that recent work \citep[e.g.][]{Sullivan2024, Sullivan2025} has shown that AGN- and gravitationally-induced NTP is only weakly sensitive to the underlying cluster environment, with the primary environmental dependence arising from the inner gas density slope. The density profile we adopt, Equation \eqref{Perseus gas density}, has a nearly constant-density core, with a logarithmic gas density slope of $\varepsilon \simeq 0.03$ within the central 20~kpc. Uncertainties in these observed profiles are otherwise insignificant, and are thus neglected in this work.

We take Perseus' size as $r_{500}=59.7^\prime$ \citep{Urban2014}, which corresponds to $r_{500} = 1.31$~Mpc at Perseus' redshift. This corresponds to a virial mass of $M_{500} = 5.89\times 10^{14}$~$\mathrm{M}_\odot$, which we use as an approximation to Perseus' halo mass.

\subsubsection{Perseus' background cooling rate}\label{Section 2.1.2}

We model the ICM cooling rate based on these observed environmental profiles, as a comparison to the heating rate induced in regions of the cluster where AGN feedback occurs. We assume this gas cooling only occurs outside the region where the AGN inflates cavities. In this work, we determine Perseus' volumetric cooling rate \citep[as in, e.g.][]{Benson2010, MoBoschWhite2010} by
\begin{equation}\label{cooling rate}
    C(r, T)=n_\mathrm{H}^2(r)\Lambda (T, Z),
\end{equation}
as a function of the hydrogen number density, which is $n_\mathrm{H} \simeq \frac{4}{9}n_\mathrm{gas}$ for a fully ionised medium with primordial abundances \citep[e.g.][]{Sarazin1988}, and the cooling function, $\Lambda(T, Z)$, which depends on the gas temperature and metallicity, $Z$. We use the \citet{SutherlandDopita1993} cooling function, interpolated from the observed temperature profile at each cluster radius, and assume a fixed metallicity of $Z=0.3Z_\odot$ consistent with observations of Perseus \citep[e.g.][]{Werner2013}.

\subsection{Modelling the AGN outburst energetics}\label{Section 2.2}

\subsubsection{The RAiSE model}\label{Section 2.2.1}

In this work, we simulate and evolve jet outbursts with a lobed morphology (consistent with those in Perseus) using the dynamical model RAiSE \citep[Radio AGN in Semi-analytic Environments;][]{Turner2015, Turner2018, Turner2020, Turner2023, Turner2026}. As inputs, RAiSE requires the jet power and active age of the outburst, as well as the gas density and central temperature of the cluster environment, which is then modelled by a piece-wise power-law density profile within an isothermal atmosphere. As outputs, RAiSE provides the pressure, size and volume of the jet lobe and its bow shock at each time step up to the active age. Using this model, we can measure the energetics of the shocked gas shell and the under-dense gas lobe well after the end of the active phase \citep[cf.][]{TurnerSullivan2026}.

From this information, we can infer the heating rate of the AGN outburst over its duration. The partition of the energy imparted by this jet-induced heating (i.e. determining the kinetic energy imparted on the gas) is considered in Section \ref{Section 2.2.8} hereafter. We detail the approach to deriving the AGN heating rate below, when describing outbursts of general jet power and duration. We consider a single-sided outburst into one hemisphere of the cluster, which we assume is symmetric in the other cluster hemisphere. Further, we assume that all displaced gas remains non-relativistic, with an adiabatic index of $\gamma=\frac{5}{3}$. For the environment, we use the intracluster medium defined in Section \ref{Section 2.1}. 

\subsubsection{Energetics of the shocked gas shell}\label{Section 2.2.2}

During the active phase of the outburst, RAiSE models the displacement of gas within the volume interior to the bow shock, including the jet-inflated lobe. This gas becomes swept up in the shocked shell region between the lobe and the bow shock at the end of the active phase, and gains internal energy, relative to its initial state, after the outburst is over. Thereafter, the shocked gas will infall toward the cluster centre and re-distribute its energy throughout the volume interior to the bow shock. 

The difference in internal energy of this gas, measured before and after the outburst, is
\begin{equation}\label{shocked shell internal energy}
    \Delta U_\mathrm{int,\,shock} = \frac{1}{(\gamma-1)}[p_\mathrm{shock}-\left<p_\mathrm{th}\right>_\mathrm{shock}]~V_\mathrm{shock},
\end{equation}
in terms of the gas pressure at the shock, $p_\mathrm{shock}$, and the volume of the shocked shell region, $V_\mathrm{shock}$, each obtained at the end of the active phase from RAiSE. The internal energy of this shocked gas before the outburst is captured by the average thermal pressure of the initial isothermal atmosphere inside the volume of the shocked shell,
\begin{equation}
    \left<p_\mathrm{th}\right>_\mathrm{shock} = \frac{2\pi \int_0^{R_\mathrm{shock}} r^2f_\mathrm{shock}(r)p_\mathrm{th}(r)~\mathrm{d}r}{V_\mathrm{shock}},
\end{equation}
in terms of $R_\mathrm{shock}$, the size of the bow shock at the end of the active phase, and the profile $f_\mathrm{shock}(r)$, which is the filling factor of shocked shell gas -- i.e. the fraction of the cluster's surface area at a given radius occupied by this material -- at the end of the active phase; these properties are also all obtained from RAiSE. 

This shock-heated gas is swept up by the lobe, increasing its gravitational potential energy over the course of the outburst; however, this gas will eventually fall back towards the core, as a reversible process, resulting in no change in gravitational energy through this mechanism. The change in state of this gas upon returning to its approximate equilibrium position is therefore captured by the component change in internal energy due to the AGN jet power, as calculated by RAiSE \citep{Turner2026}. 

Because the relevant timescale for radiative cooling is longer than the jet outburst duration, the cooling losses remain small compared to the injected energy, except in the most rapidly cooling central regions. Neglecting cooling in this region does not affect our conclusions. We thus use the change in internal energy of the shocked gas to capture the heating supplied by the jet, i.e. $E_\mathrm{jet}=\Delta U_\mathrm{int,\,shock}$. This energy can then induce NTP in the ICM as the gas returns to hydrostatic equilibrium. 

\subsubsection{Heating rate of the AGN jet}\label{Section 2.2.3}

We calculate the volumetric heating rate from the shocked gas shell, upon returning to approximate hydrostatic equilibrium. This captures the volumetric heating rate supplied by the jet. We assume that the supplied energy, $E_\mathrm{jet}$, is distributed uniformly inside the volume interior to the bow shock (i.e. $V_\mathrm{lobe} + V_\mathrm{shock}$, where $V_\mathrm{lobe}$ is the volume of the lobe) at the end of the outburst. Further, we assume that this heating rate describes the jet heating over the entire duration of the outburst, $t_\mathrm{on}$. This gives a constant volumetric heating rate, $\mathcal{H}_\mathrm{on}$, interior to the bow shock, up to the end of the active phase.

Following \citet{Sullivan2025}, we assume a volumetric jet heating rate of the form
\begin{equation}\label{jet heating rate}
\begin{aligned}
    \mathcal{H}_\mathrm{jet}&=\sqrt{\delta}~\mathcal{H}_\mathrm{on}, \\
    \mathcal{H}_\mathrm{on}&= \frac{E_\mathrm{jet}}{(V_\mathrm{lobe}+V_\mathrm{shock})~t_\mathrm{on}},
\end{aligned}
\end{equation}
where $\delta$ is the AGN duty cycle, defined as the average amount of time the AGN jet is `switched on' as a fraction of its total lifecycle:
\begin{equation}\label{AGN jet duty cycle}
    \delta \equiv \frac{t_\mathrm{on}}{t_\mathrm{life}}=\frac{t_\mathrm{on}}{t_\mathrm{on} + t_\mathrm{off}}.
\end{equation}
We designate the AGN as either `on' or `off' based on whether the source is undergoing jet activity. 

The $\sqrt{\delta}$ term in Equation \eqref{jet heating rate} is used to weight the jet's heating rate as the time-average of the squares of the on, i.e. $\mathcal{H}=\mathcal{H}_\mathrm{on}$, and off, i.e. $\mathcal{H}=0$, states. This enables us to model the time-average NTP induced in the system, because $p_\mathrm{nt} \propto \mathcal{H}^2$ (see Section 3.3.3 of \citealt{Sullivan2025} for discussion).

\subsubsection{Energetics of the under-dense gas lobe}\label{Section 2.2.4}

We consider the buoyant rise of under-dense lobe material into the cluster after the active phase of the jet \citep[cf.][]{TurnerSullivan2026}; we refer to the lobe material after jet activity has ceased as the bubble, and we assume that this bubble can dissipate its energy as turbulence into the surrounding medium as it rises and displaces gas. 

This under-dense gas will have increased gravitational potential after the outburst, gaining potential energy
\begin{equation}\label{bubble gravitational energy}
    \Delta U_\mathrm{grav,\,lobe} = 2\pi \int _0^{R_\mathrm{lobe}} r^2f_\mathrm{lobe}(r) \left[\rho_\mathrm{lobe} - \rho_\mathrm{gas}(r)\right]\Phi(r)~\mathrm{d}r,
\end{equation}
in terms of $R_\mathrm{lobe}$, the size of the lobe at the end of the active phase; $\rho_\mathrm{lobe}$, the density of the relativistic rest mass injected by the jet into the lobe during the active phase; and the profile $f_\mathrm{lobe}(r)$, which is the filling factor of the lobe -- as before, the fraction of the cluster's surface area at a given radius occupied by this material -- at the end of the active phase; these properties are all also obtained from RAiSE. We model the gravitational potential, $\Phi(r)$, as the potential traced by isothermal gas in hydrostatic equilibrium \citep[up to a constant, $\Phi_0$; see e.g.][]{VernaleoReynolds2007, BambicReynolds2019},
\begin{equation}\label{bubble gravitational potential}
    \Phi(r)= \Phi_0 - \frac{k_\mathrm{B}T}{\mu m_\mathrm{p}}\ln \rho_\mathrm{gas}(r).
\end{equation}
Here, $k_\mathrm{B}$ is the Boltzmann constant, and $\mu=0.60$ is the mean molecular weight. This derivation of the potential energy change, Equation \eqref{bubble gravitational energy}, also assumes the adiabatic expansion of the bubble, and that $p_\mathrm{th}(r)\to0$ as $r\to \infty $.

We assume that this potential energy corresponds to the work done displacing gas during the bubble's adiabatic expansion and buoyancy. This work implicitly draws from the enthalpy of the bubble gas, which includes its internal energy, and so we do not count this energy separately. We denote the bubble's available energy as $E_\mathrm{bubble} = \left|\Delta U_\mathrm{grav,\,lobe}\right|$, and assume that this is transferred to displaced gas, inducing NTP wherever the gas infalls and returns to equilibrium. 

\subsubsection{Heating rate of the AGN bubble}\label{Section 2.2.5}

For the volumetric heating rate of the bubble, we modify the general equations proposed by \citet{Begelman2001} and \citet{Roychowdhury2004}, which describe time-averaged bubble heating within the cluster's spherical volume. These approaches provide the most widely used, physically motivated model of AGN bubble heating. The conversion of this bubble heating to kinetic energy in the intracluster medium is treated in Section \ref{Section 2.2.8}.

For our work, we consider the case of a single bubble (as opposed to ubiquitous bubble heating) rising through the cluster hemisphere. Consistent with \citet{Begelman2001} and \citet{Roychowdhury2004}, we make the following assumptions:
\begin{enumerate}
    \item the bubble rises adiabatically, with energy $\propto p_\mathrm{bubble}V_\mathrm{bubble}$, and
    
    \item the bubble's pressure at any point along its propagation axis is proportional to the thermal pressure of the surrounding gas at that location.
\end{enumerate}
Furthermore, to accurately model the heating rate due to a single bubble rising along some propagation axis, $z$, we make the additional assumptions:
\begin{enumerate}
    \setcounter{enumi}{2}
    \item the bubble ablates as it rises, due to shredding and turbulent mixing at the back of the bubble, causing the bubble's volume -- and thus its energy -- to reduce by some factor $\propto \frac{1}{z^a}$ for $a>0$, and
    \item any cluster weather along the bubble's propagation axis is negligible.
\end{enumerate}

These assumptions determine the proportionality of the bubble's volumetric heating rate along its propagation axis, which in our model follows
\begin{equation}\label{bubble heating assumption}
    \mathcal{H}_\mathrm{bubble}(z) \propto -\nabla \cdot \Big( \frac{p_\mathrm{th}(z)V_\mathrm{bubble}}{z^a} \hat{\boldsymbol{z}} \Big) \propto - \nabla \cdot \Big( \frac{[p_\mathrm{th}(z)]^{\frac{(\gamma-1)}{\gamma}}}{z^a} \hat{\boldsymbol{z}}\Big),
\end{equation}
and by expanding the radial derivative,
\begin{equation}\label{bubble heating rate proportionality}
    \mathcal{H}_\mathrm{bubble}(z) \propto -\frac{[p_\mathrm{th}(z)]^{\frac{(\gamma-1)}{\gamma}}}{z^{a+1}} \left[\frac{(\gamma-1)}{\gamma}\frac{\mathrm{d}\ln p_\mathrm{th}(z)}{\mathrm{d}\ln z} - a\right],
\end{equation}
where the value of $a$ is the power-law exponent of the rate of bubble ablation. 

Observationally, ghost cavities are typically observed within a few tens to a few hundred kpc of the cluster core \citep{Birzan2004, Rafferty2006, DunnFabian2004}. For ablation to prevent large bubbles surviving beyond this region, we require $a>0.4$ in Perseus' environment; no constraint on its upper limit is available. We investigated ablation rates of $a\in[0.5, 1.5]$ to assess their impact on our results. Low ablation rates ($a\lesssim 1$) result in less energy being deposited near the bubble's initial location, allowing more energy to be transported to larger radii. Conversely, high ablation rates ($a\gtrsim 1$) concentrate more of their energy closer to the bubble's initial location. For this range of values, the NTP fractions we predict in the regions subject to bubble heating (i.e. the two central-most XRISM bins) can change by at most 2 percentage points, comparable to the observational uncertainties. The ablation rate is therefore an important systematic uncertainty in our results that follow, although our overall conclusions are unaffected. In the absence of an observational constraint, we adopt $a=1$ as our fiducial value hereafter.

We constrain the bubble heating rate, Equation \eqref{bubble heating rate proportionality}, by assuming that each jet outburst inflates an under-dense bubble of energy, $E_\mathrm{bubble}$, which is used up during its adiabatic expansion, and that this occurs once per AGN lifecycle. This implies that along its propagation axis, the volumetric heating rate of the bubble is
\begin{equation}
    \mathcal{H}_\mathrm{bubble}(z) = \delta~\frac{E_\mathrm{bubble}}{t_\mathrm{on}} h(z)q^{-1},
\end{equation}
in terms of the active age and the assumed AGN duty cycle, and where the dependence on $z$ is captured by the function (Equation \ref{bubble heating rate proportionality}, with $a=1$)
\begin{equation}\label{little h}
    h(z) = -\frac{[p_\mathrm{th}(z)]^{\frac{(\gamma-1)}{\gamma}}}{z^2} \left[\frac{(\gamma-1)}{\gamma}\frac{\mathrm{d}\ln p_\mathrm{th}(z)}{\mathrm{d}\ln z} -1\right],
\end{equation}
and with the heating rate normalised by the scalar
\begin{equation}\label{q norm}
    q \equiv \int _\mathcal{V} h(z)~\mathrm{d}V,
\end{equation}
where $\mathcal{V}$ is the cluster volume traced by the bubble's wake as it rises. We use $E_\mathrm{bubble}$ as derived in Section \ref{Section 2.2.4} above. 

This normalisation requires a coordinate transformation of the bubble heating rate into radial coordinates, including a prescription for the bubble's filling factor, $f_\mathrm{bubble}(r)$. This filling factor is required to model the cluster volume through which the bubble dissipates its energy, as it rises and displaces gas through some cross-sectional area of the cluster. As this requires an extension to the RAiSE model (which only captures the outburst energetics until the end of the active phase), we turn to this prescription below.

\begin{figure}
    \centering
    \includegraphics[width=0.5\textwidth]{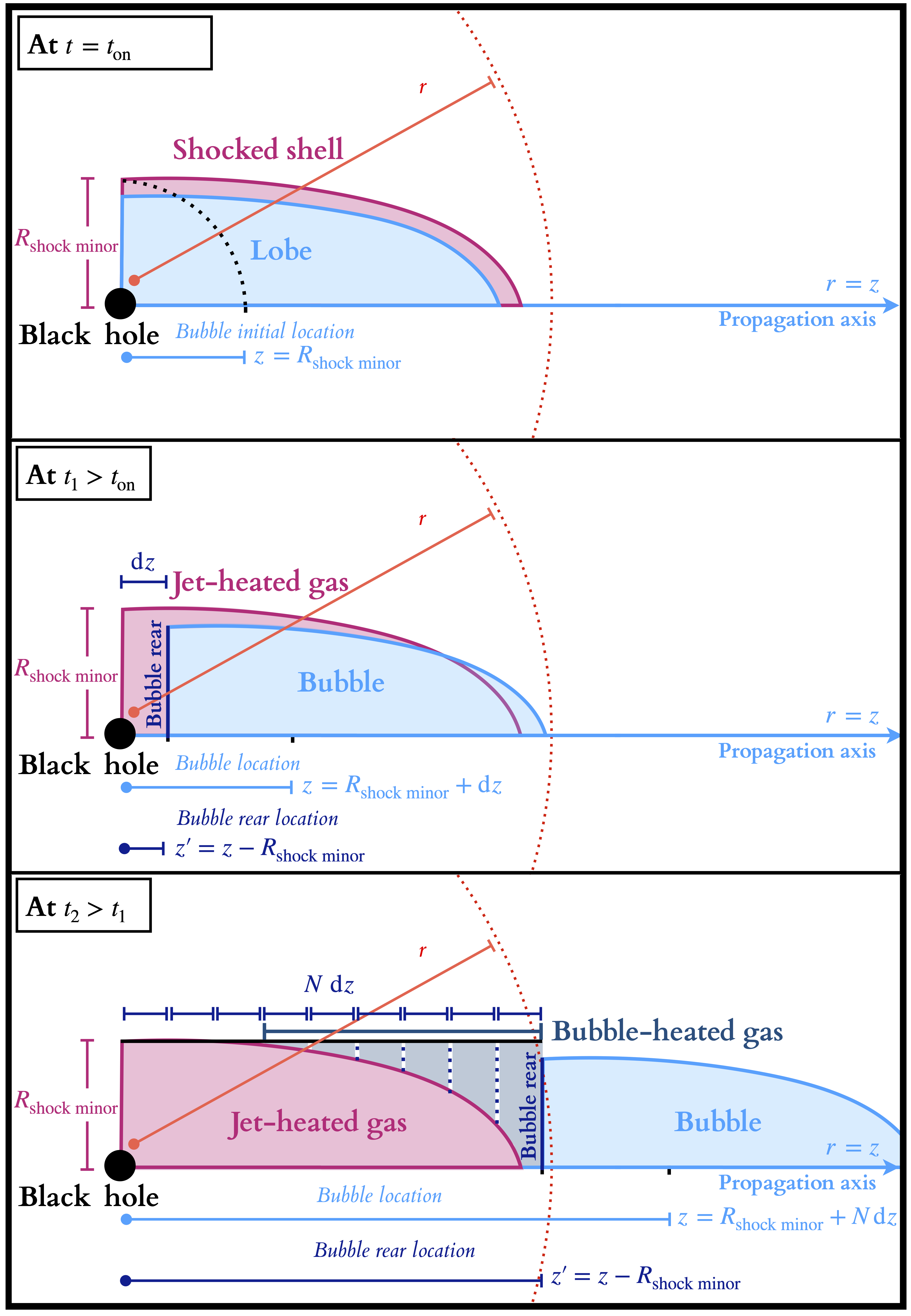}
    \caption{The evolution of the bubble over three time steps: i) at the end of the active phase, corresponding to the initial lobe, ii) after rising some length $\mathrm{d}z$ along its propagation axis, and iii) after rising some length $N~\mathrm{d}z$. This set-up of cylindrical bands of thickness $\mathrm{d}z$ and cylindrical radius $R_\mathrm{shock~minor}$ cleared along the bubble's wake determines the region in which bubble heating occurs in our model; jet heating occurs in the initial volume interior to the bow shock.}
    \label{Fig - Bubble propagation}
\end{figure}

\subsubsection{The buoyant rise of the AGN bubble}\label{Section 2.2.6}

For calculating the filling factor through which the bubble dissipates its energy, we make one additional assumption:
\begin{enumerate}
    \setcounter{enumi}{4}
    \item the bubble has a constant radius perpendicular to its propagation axis, leaving behind a wake of constant cross-sectional area that displaced gas infalls into.
\end{enumerate}
This allows us to parameterise the cluster volume through which bubble heating induces NTP in the gas -- i.e. within the bubble's wake -- as it rises through the gas medium. This implicitly assumes that if the bubble pancakes, which would gradually halt its rise and leave its wake terminating in a widened structure, this must occur beyond the region where most of the bubble heating occurs (see Section \ref{Section 3.2}). We also note that real bubbles will expand adiabatically as they rise through lower-pressure gas, regardless of whether they pancake, with their radius scaling as $R_\mathrm{bubble}\propto p_\mathrm{th}^{-1/(3\gamma)}$ when in pressure equilibrium. In Perseus' environment, this expansion is modest (a 6.6~kpc bubble will expand to 7.1~kpc after rising buoyantly out to 30~kpc); we neglect this increase of approximately 7 per cent. Under this simplification, we parameterise the bubble filling factor by the initial, $z=z_\mathrm{initial}$, and maximal, $z=z_\mathrm{max}$, location of the bubble along its propagation axis. We then calculate the fraction of the cluster's surface area, at a given radius, that the bubble traces as it rises between these locations. 

To model the initial location of the bubble, we use the fact that at the end of the active phase, pressure equilibrium is likely to hold on the sides of the initial bubble, corresponding to the minor axis of the shocked shell; i.e. $p_\mathrm{bubble}~\simeq~p_\mathrm{th}(r=R_\mathrm{shock~minor})$ at $t=t_\mathrm{on}$. This is supported by the head of the jet being only weakly supersonic (discussed, for Perseus, in Section \ref{Section 2.3.2}), suggesting that the sides of the lobe will be subsonic. Using this initial condition, the coordinate $z_\mathrm{initial}=R_\mathrm{shock~minor}$ best describes the bubble's properties at its initial location. For the axis ratio used in RAiSE, this entails that $z$ approximately traces the centre of the bubble as it rises through the cluster.

For the maximal extent of the bubble, we use the fact that bubbles are expected to lose their enthalpy and fully mix with the intracluster medium within a few pressure scale heights, $H_{p_\mathrm{th}}\equiv \left|\frac{\mathrm{d}\ln p_\mathrm{th}}{\mathrm{d}r}\right|^{-1}$ \citep[e.g.][]{Churazov2002, Zhang2018}. In this work, we fix the maximal extent of the bubble to be $z_\mathrm{max} =3H_{p_\mathrm{th}}$,\footnote{Our results are insensitive to this scale factor within the range $z_\mathrm{max}~\in~[$200~kpc$, r_{500}]$. At larger values, a small artificial spike in the NTP fraction occurs at $\simeq 2r_{500}$, when the denominator of Equation \eqref{velocity kick} briefly passes through zero.} calculating the pressure scale height at the edge of the lobe, at the end of the active phase, i.e. at $r=R_\mathrm{lobe}$.

To model the rise of the buoyant bubble from $z=R_\mathrm{shock~minor}$ to $z=3H_{p_\mathrm{th}}$, we build a two-dimensional bubble filling factor array, as a function of i) the cluster's halocentric radius, $r$, and ii) the distance the rear of the bubble has travelled along its propagation axis, i.e. $z^\prime = z-R_\mathrm{shock~minor}$. If the rear of the bubble is located at $z_i^\prime$, this implies that displaced gas will infall into the cylindrical band of thickness $\mathrm{d}z_i^\prime =z_i^\prime -z_{i-1}^\prime$ and cylindrical radius $R_\mathrm{shock~minor}$, corresponding to the bubble's wake. 

Furthermore, for consistency, we excise the cluster volume interior to the bow shock at the end of the active phase from each of these cylindrical slices. This is because the displacement of gas within this region occurs during the active phase, which RAiSE models, and is already treated by our AGN jet heating model above (Section \ref{Section 2.2.2}).

Figure \ref{Fig - Bubble propagation} shows the bubble rising over three time steps, beginning with the initial lobe at the end of the active phase, and two different snapshots thereafter. This diagram shows the evolution of the location of the bubble and its rear along the propagation axis, as well as the cylindrical bands vacated by the bubble at each location. At $t=t_1$ there are no cylindrical bands available for bubble heating, as the bubble's wake is entirely contained within the volume interior to the bow shock; by $t=t_2$, several cylindrical bands are available, of different perpendicular height above the initial bow shock along the propagation axis.

At a given radius, $r$, a subset of these cylindrical bands will occupy some fraction of the sphere's surface area. These cylindrical band filling factors correspond to each element of what we refer to as the bubble's filling factor matrix, $f_\mathrm{bubble}(r, z^\prime)$. This determines the amount of bubble-induced heating that goes into each cylindrical band, at a given $r$. Using this matrix, the radial profile for the volumetric heating rate of the bubble is
\begin{equation}\label{bubble radial heating rate}
    \mathcal{H}_\mathrm{bubble}(r) = \frac{\sum _i \Big[f_\mathrm{bubble}(r, z_i^\prime)~\mathcal{H}_\mathrm{bubble}(z_i^\prime) \Big]}{f_\mathrm{bubble}(r)},
\end{equation}
where $f_\mathrm{bubble}(r)=\sum_i f_\mathrm{bubble}(r, z_i^\prime)$ is the bubble's filling factor over all bands at each radius. We use these filling factors to parameterise the cluster volume over which the bubble's heating rate is distributed, as the bubbles rise; in terms of this filling factor matrix, the normalisation in Equation \eqref{q norm} then becomes
\begin{equation}
    q= 2\pi \int _0^{\infty } r^2 \sum _i \Big[f_\mathrm{bubble}(r, z_i^\prime)~h(z_i^\prime) \Big]~\mathrm{d}r.
\end{equation}

\subsubsection{The bubble energy dissipation timescale}\label{Section 2.2.7}

We make one important note regarding the timescales assumed in this bubble heating profile. Clusters often have several bubbles in their intracluster medium at any moment in time, as the buoyant rise time of a bubble is typically much greater than the AGN lifecycle; this is evident from the ghost cavities in Perseus \citep[e.g.][]{Fabian2006}. However, in the bubble heating modelled above, we assumed that only one bubble, of energy $E_\mathrm{bubble}$, rises from the core to the cluster outskirts. This is equivalent to the assumption that the dissipation timescale of bubble-induced turbulence is equal to the AGN lifecycle: i.e. at each halo radius only one bubble generates turbulence, and after one AGN lifecycle, as a new bubble rises to replace the previous bubble, it encounters an unperturbed hydrostatic equilibrium atmosphere which it will displace gas from.

This approach thus assumes that at each halo radius only one bubble is heating the medium, and that all of the past outbursts (each corresponding to higher-radius bubbles, many times older than the current outburst) were all of the same characteristic energy (i.e. with the same jet power and active age). These assumptions are relaxed and discussed further in Section \ref{Section 3.3}.

\subsubsection{The AGN-induced kinetic velocity}\label{Section 2.2.8}

The energy imparted by the shocked gas shell and the bubble will be partitioned into various types of energy. In this section, we determine the kinetic energy induced in the ICM. To do this, we follow the methodology outlined in \citet{Sullivan2025}. This solves for the propensity for the injection of energy into radial gas shells to induce velocities, either inwards or outwards, based on thermodynamic arguments. The resulting kinetic energy kick corresponds to an effective gas velocity, i.e. the kinetic velocity, which represents the kinetic energy per unit mass imparted to the gas, encompassing all of the resulting gas motions (e.g. turbulence and coherent flows). This is given by
\begin{equation}\label{velocity kick}
    v_\mathrm{kin}(r) = \frac{(\gamma-1)\mathcal{Q}(r)}{\left[\frac{\mathrm{d}p_\mathrm{th}(r)}{\mathrm{d}r} + 2 \gamma \frac{p_\mathrm{th}(r)}{r}\right]},
\end{equation}
in terms of the gas's thermal pressure profile and its radial derivative (using the environment detailed in Section \ref{Section 2.1}), and some radial profile describing the volumetric energy injection rate, $\mathcal{Q}(r)$. The fraction of this kinetic energy that sustains NTP is parameterised by the parameter, $\zeta_\mathrm{nt}$, such that the non-thermal velocity of the gas at any radius is
\begin{equation}\label{non-thermal velocity}
    v_\mathrm{nt}^2(r)=\zeta_\mathrm{nt}v_\mathrm{kin}^2(r).
\end{equation}
We adopt $\zeta_\mathrm{nt}=1$ as our fiducial value, corresponding to the upper limit in which all of the kinetic energy induced by the AGN sustains NTP. This choice is the appropriate counterpart to the XRISM observations when including both velocity dispersions and bulk velocities in their NTP fractions (Section \ref{Section 2.5}). We discuss the effect of $\zeta_\mathrm{nt}<1$ in Section \ref{Section 3.5}.

We model the overall radially-averaged volumetric energy injection rate, $\mathcal{Q}_\mathrm{inj}(r)$, in the cluster core. This is captured by taking the root-mean-square of the AGN jet and bubble heating rates, and the background cooling rate of the ambient medium, all weighted by their cluster occupation, i.e. their filling factors. We assume that these filling factors parameterise the entire cluster volume, with an identical pair of jets and bubbles replicated across the other cluster hemisphere. This gives the volumetric energy injection rate, at each halocentric radius, of
\begin{equation}\label{AGN heating rate}
    \mathcal{Q}_\mathrm{inj}(r)=\sqrt{f_\mathrm{jet}(r)\mathcal{H}_\mathrm{jet}^2(r)+f_\mathrm{bubble}(r)\mathcal{H}_\mathrm{bubble}^2(r)
    +f_\mathrm{cool}(r)C^2(r)},
\end{equation}
where $f_\mathrm{jet}(r)=f_\mathrm{lobe}(r)+f_\mathrm{shock}(r)$ is the sum of the filling factors of the jet lobe and the shocked shell, i.e. corresponding to the region interior to the bow shock, obtained by RAiSE; $f_\mathrm{bubble}(r)$ is the bubble's filling factor over all bands at each radius, which is used to weight the bubble's square volumetric heating rates,
\begin{equation}\label{bubble square radial heating rate}
    \mathcal{H}^2_\mathrm{bubble}(r) = \frac{\sum _i \Big[f_\mathrm{bubble}(r, z_i^\prime)~\mathcal{H}^2_\mathrm{bubble}(z_i^\prime) \Big]}{f_\mathrm{bubble}(r)};
\end{equation}
and $f_\mathrm{cool}(r)$ is the filling factor for the cluster's cooling region, which is the volume of the remaining cluster after excising the region where gas is displaced by the AGN. By construction, this profile, $f_\mathrm{cool}(r)$, represents the cluster volume minus the cylinder of radius $R_\mathrm{shock~minor}$, centred at the origin and extending in each hemisphere to $z=3H_{p_\mathrm{th}}$.

\subsubsection{The AGN-induced non-thermal pressure fraction}\label{Section 2.2.9}

The effective energy injection rate from the AGN (Section \ref{Section 2.2.8}), upon partitioning this injected energy into thermal and kinetic energy components, predicts a kinetic velocity profile, which can be converted to an induced NTP fraction. From \citet{Sullivan2025}, this can be represented as a ratio of gas velocities,
\begin{equation}\label{NTP fraction}
    \mathcal{F}(r)=\frac{v_\mathrm{nt}^2(r)}{v_\mathrm{th}^2(r) + v_\mathrm{nt}^2(r)},
\end{equation}
where $v_\mathrm{nt}(r)$ is the gas velocity sustaining NTP, and
\begin{equation}\label{thermal velocity}
    v_\mathrm{th}(r)=\sqrt{\frac{3k_\mathrm{B}T(r)}{\mu m_\mathrm{p}}}
\end{equation}
is the thermal velocity profile of the gas medium. When our AGN predictions are presented for Perseus' cavity outbursts, in Section \ref{Section 3.2}, we will consider the total non-thermal velocity given by 
\begin{equation}\label{total non-thermal velocity}
    v_\mathrm{nt}(r)=\sqrt{v_\mathrm{nt,\,agn}^2(r)+v_\mathrm{nt,\,grav}^2(r)},
\end{equation}
assuming that AGN- and gravitationally-driven gas motions are uncorrelated, and that their kinetic energies add. Here, $v_\mathrm{nt,\,agn}(r)$ is the AGN-induced non-thermal velocity, obtained from the kinetic velocity in Equation \eqref{velocity kick}, with $\mathcal{Q}=\mathcal{Q}_\mathrm{inj}(r)$ from Equation \eqref{AGN heating rate}, and scaled by the fraction of kinetic energy sustaining NTP, $\zeta_\mathrm{nt}$. We assume that $v_\mathrm{nt,\,grav}(r)$ describes the gravitationally-induced non-thermal velocity profile, due to mergers and accretion in the outer halo; we derive this additional component in Section \ref{Section 2.4} below.

The AGN model described in this section requires as inputs the jet power, active age and the AGN duty cycle, in a known cluster environment. Below, we now turn to observations of Perseus' cavities, which we use to place priors on these outburst properties. 

\subsection{Perseus' observed cavities}\label{Section 2.3}

\subsubsection{Perseus' cavity enthalpies}\label{Section 2.3.1}

We now consider observational constraints on the jet power, active age, and duty cycle of the outbursts in Perseus, to inform the prior probability functions for our model (i.e. Section \ref{Section 2.2}). Observationally, Perseus hosts several jet-inflated X-ray cavities: two inner cavities aligned along the North/South (N/S) direction, and two outer or `ghost cavities' around $\simeq 30$~kpc aligned along the North-west/South (NW/S) direction \citep{Fabian2000, Fabian2003, Fabian2006}. While there are no direct observational constraints on the intrinsic properties of these outbursts (e.g. the jet power, duration and lifecycle), we can make indirect estimates based on the available X-ray observations. 

In this work, we focus on estimating the outburst properties for Perseus' current outbursts: the inner N and S cavities. We do not model the outbursts that inflated Perseus' ghost cavities, as their outburst properties are more challenging to infer observationally. In particular, whilst the active ages of the inner cavities can be estimated more reliably (Section \ref{Section 2.3.2} below), sound-crossing or buoyant rise timescales for the ghost cavities \citep[e.g.][]{Birzan2004} only estimate the time since they were inflated, leaving their jet powers poorly constrained. Earlier outbursts are incorporated implicitly in our bubble-heating model (see Section \ref{Section 2.2.7}), such that a bubble of the same energy is inflated once per AGN lifecycle, with each bubble heating its surrounding ICM until a new identical bubble rises to replace it. This model choice is supported by the comparable cavity enthalpies of Perseus' inner and ghost cavities \citep[see][]{Birzan2004}. We investigate the effect of higher- and lower-powered bubbles in Perseus' AGN history (such as those that inflated its ghost cavities) in Section \ref{Section 3.4}.

Cavity jet powers are typically estimated by dividing the enthalpy of gas inside an inflated cavity by a measure of the active age of the source \citep[e.g.][]{Birzan2004, DunnFabian2004, Rafferty2006}. For gas inside an inflated cavity of known pressure and volume, its cavity enthalpy is
\begin{equation}
    H_\mathrm{cavity}=\frac{\gamma}{\gamma-1}p_\mathrm{cavity}V_\mathrm{cavity}.
\end{equation}
We assume an adiabatic index of $\gamma=\frac{5}{3}$, i.e. that the lobe plasma is monatomic and non-relativistic. This choice is motivated by observations of low-powered Fanaroff-Riley type-I \citep[FR-I;][]{FanaroffRiley} sources in clusters -- of which Perseus' radio galaxy NGC 1275 is one \citep{BrownAdams2011} -- which find that non-relativistic particles dominate their lobe energetics \citep{CrostonHardcastle2013}. Similarly, hydrodynamical simulations typically find that the majority of lobe particles are non-relativistic after the initial moments of the jet outburst \citep[e.g.][]{YatesJones2021}.

Perseus' N and S inner cavity enthalpies have been measured extensively from X-ray observations \citep[e.g.][]{Birzan2004, DunnFabian2004}. Recently, \citet{Timmerman2022} used an X-ray and radio hybrid approach, and found that Perseus' S inner cavity consists of a faint extended component, generally included in X-ray volume calculations, which when excluded reduces its volume significantly \citep[cf.][]{Birzan2004, Rafferty2006}; they attributed this faint component to a likely earlier outburst. However, the energetics of this relic volume may still be important, and could be a sign of a more complex outburst history, e.g. the jet being disrupted by its environment.

In this work, we will consider the hybrid cavity volume obtained for the N inner cavity by \citet{Timmerman2022}, but for the S inner cavity, we will instead use both the hybrid and the X-ray only cavity volumes, leaving the interpretation of the possible relic volume to the reader. These volumes are given as $V_{N,\,\mathrm{cavity}}=1020^{+190}_{-30}$~kpc$^3$, and either $V_{S,\,\mathrm{cavity}}=223^{+64}_{-12}$~kpc$^3$ (the hybrid volume) or $V_{S,\,\mathrm{cavity}}=2160^{+610}_{-130}$~kpc$^3$ (the X-ray only volume) for Perseus' inner cavities, respectively; these values correspond to medians and $16^\mathrm{th}$-$84^\mathrm{th}$ percentiles. These volumes correspond to cavity enthalpies of $H_{N,\mathrm{cavity}}=5.38^{+1}_{-0.16}\times 10^{51}$~J and either $H_{S,\,\mathrm{cavity}}=1.02^{+0.29}_{-0.05} \times 10^{51}$~J (using the hybrid volume) or $H_{S,\,\mathrm{cavity}}=9.84^{+2.78}_{-0.59} \times 10^{51}$~J (using the X-ray only volume), when assuming that each cavity is in approximate pressure equilibrium with the intracluster medium, taking the ambient thermal pressure at the radius of each cavity's centre \citep[this ambient pressure is also given in][]{Timmerman2022}. 

\renewcommand{\arraystretch}{1.5}
\begin{table*}
\begin{tabular}{ |p{8cm}||p{3.5cm}|p{4cm}| }
\hline
\rowcolor{lightgray!30} \textbf{Perseus' observed cavities}
 &  \multicolumn{1}{|c|}{\textbf{Active age}} & \multicolumn{1}{|c|}{\textbf{Jet power}}\\
\hline\hline
\rowcolor{white} \cellcolor{lightgray!30}\textbf{N} inner cavity & \textit{$t_\mathrm{on}=2.8~\mathrm{Myr}$} & \textit{$Q_\mathrm{jet}=6.18^{+1.15}_{-0.18}\times 10^{37}~\mathrm{W}$}  \\
\hline
\rowcolor{white} \cellcolor{lightgray!30} \textbf{S} inner cavity (using the radio/X-ray hybrid volume) & \textit{$t_\mathrm{on}=1.5~\mathrm{Myr}$} & \textit{$Q_\mathrm{jet}=2.21^{+0.63}_{-0.12}\times 10^{37}~\mathrm{W}$}  \\
\hline
\rowcolor{white} \cellcolor{lightgray!30} \textbf{S} inner cavity (using the X-ray only volume) & \textit{$t_\mathrm{on}=2.8~\mathrm{Myr}$} & \textit{$Q_\mathrm{jet}=11.3^{+3.19}_{-0.68}\times 10^{37}~\mathrm{W}$}  \\
\hline
\end{tabular}
\caption{The jet powers and active ages estimated for each of Perseus' cavities.}
\label{Table - Cavity simulations}
\end{table*}

\subsubsection{Perseus' cavity ages}\label{Section 2.3.2}

The duration of the outbursts is constrained below. Of note, we chose not to use the ages estimated in \citet{Timmerman2022}. These ages are based on buoyant rise timescales, calculated using the limited observational information available in most clusters, and designed to be order-of-magnitude estimates. Buoyant rise times are likely to overestimate the active age because they implicitly assume that the lobe material floats upward at its terminal velocity over its entire evolution \citep[][]{Churazov2001, EnsslinHeinz2002}, which ignores the supersonic early expansion of the jet-inflated lobes.

For Perseus, its wealth of X-ray observations enables more precise modelling for the active age of its cavity outbursts. We use the self-similar expansion relation for an over-pressured, energy-driven bubble from \citet{KaiserAlexander1997}, such that `bubble'-like cavities expand as $R_\mathrm{bubble}\propto t^{3/(5-\varepsilon)}$, in terms of the inner logarithmic gas density slope, $\varepsilon$, of the surrounding environment. As Perseus has an approximately constant-density core ($\varepsilon\simeq0$), as per Equation \eqref{Perseus gas density} on the scale of its inner cavities, this implies an outburst time of
\begin{equation}
    t_\mathrm{on}=\frac{3}{5}\frac{R_\mathrm{bubble}}{\dot{R}_\mathrm{bubble}},
\end{equation}
in terms of the bubble size and velocity. We expect this to be an approximate upper limit on the active age, as the initial jet expansion is likely more rapid \citep[see, e.g.][]{Turner2023}; the jet powers we derive based on this timescale are thus approximate lower limits. 

Perseus' N inner cavity has a size of $R_\mathrm{bubble}\simeq 6.6$~kpc \citep{Timmerman2022}, a Mach value of $\mathcal{M}=1.2$\footnote{This weakly supersonic Mach value supports the argument that the cavity is in approximate pressure equilibrium with its surrounding gas.} \citep{Graham2008}, and a local sound speed of $c_\mathrm{s}\simeq 1.17\times 10^6$~ms$^{-1}$ \citep{Fabian2003}. Taking the bubble velocity as $\dot{R}_\mathrm{bubble}=\mathcal{M}c_\mathrm{s}$, we estimate $t_\mathrm{on}\simeq 2.8$~Myr. For the smaller hybrid volume of Perseus' S inner cavity, taking its comparatively smaller extent, $R_\mathrm{bubble}\simeq 4.5$~kpc \citep{Timmerman2022}, we estimate that $t_\mathrm{on}\simeq 1.5$~Myr for this smaller outburst, in its earlier outburst stage. For the larger X-ray only volume of the S inner cavity, we simply use the outburst time of $t_\mathrm{on}\simeq 2.8$~Myr deduced from its N pair. 

These active ages are shorter than the buoyancy timescales of $t_\mathrm{on}\simeq$ 8-12~Myr for Perseus' inner cavities given in \citet{Timmerman2022}, which is expected. For comparison, if the expansion of Perseus' N cavity primarily occurred in a subsonic remnant phase, such that $R_\mathrm{bubble}\propto t^{1/(3-\varepsilon)}$ \citep{LuoSadler2010}, we would infer $t_\mathrm{on}\simeq 3.5$~Myr using the size of the shock, $R_\mathrm{shock}\simeq$15~kpc \citep{Graham2008}, as the characteristic extent of the remnant. We provide this larger value only as a comparison, to show that even with slower-than-expected bubble expansion, buoyancy timescales are overestimates. In this work, we use the active ages summarised in Table \ref{Table - Cavity simulations}. These provide the inputs to the heating model detailed in Section \ref{Section 2.2} when simulating each of Perseus' current outbursts. 

\subsubsection{Perseus' cavity jet powers}\label{Section 2.3.3}

To calculate the cavity jet powers, we divide the cavity enthalpies by our estimates for the cavity ages. We estimate median and $16^\mathrm{th}$-$84^\mathrm{th}$ percentile jet powers of $Q_{\mathrm{jet},\,N}=6.18^{+1.15}_{-0.18}\times 10^{37}$~W and either $Q_{\mathrm{jet},\,S}=2.21 ^{+0.63}_{-0.12}\times 10^{37}$~W (using the hybrid volume) or $Q_{\mathrm{jet},\,S}=11.3 ^{+3.19}_{-0.68}\times 10^{37}$~W (using the X-ray only volume) for Perseus' N and S inner cavities, respectively. 

These jet powers are summarised in Table \ref{Table - Cavity simulations}. When applying these priors to the heating model detailed in Section \ref{Section 2.2}, we use log-normal (LN) probability distributions for the jet power of each cavity, centred on the median and with asymmetric standard deviations corresponding to the $16^\mathrm{th}$-$84^\mathrm{th}$ percentiles. These distributions allow us to probabilistically sample the jet power when simulating each of Perseus' current outbursts.

\subsubsection{Perseus' AGN duty cycle}\label{Section 2.3.4}

To obtain an approximate timescale for the AGN lifecycle, we use the observed X-ray ripple wavelength of $\lambda =11$~kpc in Perseus \citep{Fabian2003}. Observational studies have interpreted these X-ray ripples as weak pressure waves in the intracluster medium, with their spacing potentially tracing (to first order, ignoring projection effects) the characteristic interval between successive AGN-driven outbursts \citep{Fabian2003, Fabian2006, SandersFabian2007}. This interpretation is supported by simulations of AGN jets, which predict that jet outbursts drive sound waves through the intracluster medium \citep[see, e.g.][]{BourneSijacki2017}. Under this simplifying assumption, we estimate the AGN lifecycle to be $t_\mathrm{life}=\lambda /c_\mathrm{s}\simeq 9.2$~Myr. We compare this with the active age of $t_\mathrm{on}\simeq 2.8$~Myr measured from Perseus' N inner cavity, allowing us to estimate a recent AGN duty cycle of $\delta \simeq 30\%$ \citep[cf.][]{Sullivan2025}. We adopt this value hereafter.

\subsection{Accounting for larger-scale turbulence}\label{Section 2.4}

\subsubsection{Insights from Perseus' entropy slope}\label{Section 2.4.1}

For completeness, we now predict the larger-scale NTP fraction profile generated by gravitational processes in Perseus' outer halo. We include this primarily to compare to the higher-radii predictions of \citetalias{XRISM_Perseus}, which are beyond the influence of AGN heating. This additional model does not impact our predictions inside Perseus' central AGN core.

For this derivation, we use insights from our previous work, \citet{Sullivan2024}. In this work, we found that idealised analytical clusters in hydrostatic equilibrium without any NTP support attain a logarithmic entropy slope of $k\simeq 1.4$ beyond $\simeq r_{500}$. In contrast, both observations \citep{Babyk2018, Ghirardini2019} and non-radiative hydrodynamical simulations \citep{TozziNorman2001, Voit2005} typically find a nearly universal logarithmic entropy slope of $k\simeq 1.1$ outside the central core. It is worth noting that other simplified analytical models also report steeper entropy slopes than this \citep[cf.][]{Molendi2025}. \citet{Sullivan2024} showed that the inclusion of a radially-increasing NTP fraction in the analytical cluster model lowers the entropy slope in the outskirts, as less entropy is needed to balance the pressure due to the halo's gravity. This inclusion produces an entropy slope consistent with the approximate universal value. In particular, for a generalised intracluster medium in hydrostatic equilibrium with a Navarro-Frenk-White dark matter profile \citep[NFW;][]{NFW1995, NFW1996, NFW1997}, $k \simeq 1.1$ is recovered for the NTP fraction profile that reaches $\mathcal{F}\simeq 20\%$ and $\mathcal{F}\simeq 34\%$ of the total gas pressure at $r_{500}$ and $2r_{500}$, respectively. This NTP fraction solution was shown to agree with simulation predictions \citep[e.g.][]{Nelson2014, Angelinelli2020} outside the cluster core. 

We cannot apply the analytical relationship from \citet{Sullivan2024}, relating the entropy slope to the NTP fraction, directly to Perseus, as this requires internal knowledge of the dark matter halo profile at all cluster radii. However, X-ray observations of Perseus have reported an entropy slope shallower than the universal expectation near $r_{500}$ \citep{Simionescu2011, Urban2014}, with recent measurements permitting slopes of $k\simeq 0.81\pm 0.25$ \citep{Matsushita2026}. Within the framework of \citet{Sullivan2024}, a shallower entropy slope would be consistent with a larger and more steeply increasing NTP fraction than inferred for the generalised cluster case. This may arise due to a dynamically more active outer halo, where high levels of accretion could plausibly contribute to increased turbulent velocities and a reduction in the effective thermal pressure support at large radii. 

We note that gas clumping in the cluster outskirts could produce a similar entropy flattening, due to its biasing of X-ray gas density measurements \citep[see][]{Simionescu2011}. However, estimates of the clumping bias in Perseus' outskirts have suggested that this factor is modest \citep[$\lesssim 8\%$;][]{Walker2022}. Similarly, \citet{Matsushita2026} found that gas clumping is not required along Perseus' relaxed arms.

\subsubsection{The gas fraction calibration}\label{Section 2.4.2}

To quantify Perseus' outskirts NTP fraction profile, we follow the approach devised in other observational works \citep[see][]{Eckert2019, Sarkar2025}, which apply constraints on the gas fraction in the outer halo. This method uses the fact that the enclosed hydrostatic mass of a cluster,
\begin{equation}\label{hydrostatic mass}
    M_\mathrm{HE}(r) = -\frac{\mathrm{d}p_\mathrm{th}(r)}{\mathrm{d}r}\frac{r^2 }{G\rho_\mathrm{gas}(r)},
\end{equation}
measured from only X-ray observables, is known to be biased when NTP is neglected, underestimating the true mass of the system \citep[e.g.][]{EttoriEckert2022}. In the above, $G$ is Newton's gravitational constant and $r$ is the halocentric radius; this equation arises from applying the hydrostatic equilibrium assumption at each radius. 

Using this hydrostatic mass further biases the observed gas fraction, which can be estimated from the ratio of the gas mass to the hydrostatic mass at each radius; this is the hydrostatic gas fraction, $f_\mathrm{gas,\,HE}(r)$. By comparing this biased observable to assumed true values of the gas fraction at a particular radius, $f_\mathrm{gas,\,true}(r)$, the NTP fraction can be solved via the differential equation \citep[derived by][]{Eckert2019}
\begin{equation}\label{gas fraction DE}
    f_\mathrm{gas,\,HE}(r) = \frac{f_\mathrm{gas,\,true}(r)}{[1-\mathcal{F}(r)]} \left[1 - \frac{p_\mathrm{th}(r)}{\left[1-\mathcal{F}(r)\right]} \frac{\mathrm{d}\mathcal{F}(r)}{\mathrm{d}r} \left(-\frac{\mathrm{d}p_\mathrm{th}(r)}{\mathrm{d}r}\right)^{-1}\right].
\end{equation}
Of note, any residual gas clumping would bias the hydrostatic gas fraction high, leading to an overestimate of the NTP fraction inferred when comparing it to an assumed true gas fraction; the NTP fractions we infer with this method should thus be regarded as upper limits.

To solve Equation \eqref{gas fraction DE}, we make one additional assumption: that the gradient of the NTP fraction in linear-log space is a constant in the outskirts. Specifically, we assume
\begin{equation}\label{linear-log NTP fraction slope}
    \frac{\mathrm{d}\mathcal{F}(r)}{\mathrm{d} \ln r} = \frac{\mathrm{d}\mathcal{F}(r)}{\mathrm{d}r}r\simeq m, \quad \mathrm{when}~~r_{500} \lesssim r \lesssim 2r_{500}.
\end{equation}
This radial range corresponds to the outer halo, where the intracluster medium is expected to approach a self-similar regime dominated purely by gravitational processes, and where hydrodynamical simulations recover this logarithmic behaviour in the NTP fraction \citep[e.g.][]{Nelson2014}. A similar behaviour was also found in our previous analytical models, which yield $m\simeq 0.19$ in this region \citep{Sullivan2024}. We adopt the constant linear-log gradient of $m=0.19$ in this region hereafter. This reduces Equation \eqref{gas fraction DE} from a differential equation to a quadratic equation, which has the solution
\begin{equation}\label{const linear-log slope NTP fraction solution}
\begin{aligned}
    \mathcal{F}(r)=1-\frac{1}{2}\frac{f_\mathrm{gas,\,true}(r)}{f_\mathrm{gas,\,HE}(r)}\left(1 + \sqrt{1-x}\right), \\
    \mathrm{for~}x \equiv 4m\frac{f_\mathrm{gas,\,HE}(r)}{f_\mathrm{gas,\,true}(r)} \frac{p_\mathrm{th}(r)}{r}\left(-\frac{\mathrm{d}p_\mathrm{th}(r)}{\mathrm{d}r}\right)^{-1},
\end{aligned}
\end{equation}
where $0\leq x\leq1$ for real-valued solutions. Using the above solution, we can determine Perseus' NTP fraction using its observed density and temperature, and some assumed constraint on its gas fraction in the outer halo.

\subsubsection{Perseus' NTP fraction in the outer halo}\label{Section 2.4.3}

To constrain Perseus' NTP fraction, we use two complementary estimates of the true gas fraction: i) the observationally-inferred values from \citet{Matsushita2026}, and ii) the halo mass-dependent scaling relations derived from the \textit{Magneticum} hydrodynamical simulations by \citet{Angelinelli2022}. The latter provides a simulation-informed expectation that is sensitive to feedback implementation \citep[e.g.][]{Bigwood2025, Seppi2026}, and is therefore used here primarily as a baseline comparison.

In \citet{Matsushita2026}, the underlying dark matter halo of Perseus is modelled as an NFW density profile with concentration $c_{200}=4$.\footnote{We note that this does not conflict with our earlier statement (Section \ref{Section 2.4.1}) regarding the inability to use the \citet{Sullivan2024} approach without assuming a dark matter halo profile. Here, we instead adopt an externally inferred mass model from the literature as an input for the plausible gas fraction range at $r_{500}$ and $r_{200}$.} Whilst this mass model is calibrated to a hydrostatic equilibrium estimate of $r_{500}$, it is less susceptible to the bias from NTP than mass models obtained by balancing the X-ray profiles of the ICM at each radius. This is illustrated by the alternative gas fraction estimate presented in \citet{Matsushita2026}, which exceeds the cosmic baryon fraction at $r_{200}$. From their NFW-based model, they give gas fractions of $f_\mathrm{gas,\,500}=0.13$ and $f_\mathrm{gas,\,200}=0.15$ at $r_{500}\simeq 1.3$~Mpc and $r_{200}\simeq$~1.8~Mpc, respectively; we take these as approximate upper limits of the true gas fraction. We assume their value of $r_{200}$ in this work hereafter.

Using their simulated cluster sample, \citet{Angelinelli2022} provide a halo mass-dependent fit for the gas depletion factor, $Y_\mathrm{gas}(r)$, which is related to the gas fraction via $f_\mathrm{gas}(r)=f_\mathrm{b, cos}Y_\mathrm{gas}(r)$. We assume a cosmological baryon fraction of $f_\mathrm{b, cos}=0.158$ \citep{Planck2016}. The fit they give is
\begin{equation}\label{Angelinelli22 depletion factor}
    Y_\mathrm{gas}(r)=\alpha\left[\frac{M_{500}}{5\times 10^{14}h^{-1}~\mathrm{M}_\odot}\right]^\beta (r/r_{500})^{\gamma + \delta \left[M_{500}/(5\times 10^{14}h^{-1}~\mathrm{M}_\odot)\right]},
\end{equation}
with the parameters $(\alpha,\beta,\gamma,\delta)=(0.733, 0.223, 0.674, -0.708)$ recovered for their median simulated cluster profiles. At Perseus' estimated halo mass, this yields $f_\mathrm{gas,\,500}=0.110$ and $f_\mathrm{gas,\,200}=0.114$ at $r_{500}$ and $r_{200}$, respectively. We interpret this as a simulation-informed lower baseline of the true gas fraction.

Together, these observational and simulation-based estimates bracket a plausible range for Perseus' gas fraction. We therefore adopt $f_\mathrm{gas,\,500}= 0.120\pm 0.01$ at $r_{500}$ and $f_\mathrm{gas,\,200} = 0.132\pm 0.018$ at $r_{200}$. These ranges are consistent with other halo mass-dependent gas fraction estimates in the literature \citep[see][]{Eckert2021}. Using Equation \eqref{const linear-log slope NTP fraction solution}, these constraints propagate to an inferred NTP fraction of $\mathcal{F}\simeq 29.8\pm 6.6\%$ at $r_{500}$ and $\mathcal{F} \simeq 39.4 \pm 9.3\%$ at $r_{200}$. Of note, these NTP fractions represent the total additional pressure support implied by the gas fraction; as such, these fractions may implicitly include contributions from magnetic fields and cosmic rays, which are each expected to be of the order of $1\%$ of the thermal pressure \citep[e.g.][]{Bonafede2010, Ackermann2014}.

\subsubsection{Extending Perseus' NTP fraction to intermediate radii}\label{Section 2.4.4}

Within $r_{500}$, the NTP fraction cannot be directly constrained from self-similar expectations alone. Instead, below we extrapolate its functional form using the calibration detailed above, normalised using the gas fraction constraints. This yields an internally consistent profile within the analytical framework, although we emphasise that the exact details of this radial profile are model-dependent and should therefore be interpreted as a possible description only.

We now refer to the NTP fraction solutions from \citet{Sullivan2024}. These were shown to be well-described by the functional form suggested by \citet{Nelson2014},
\begin{equation}\label{Nelson2014 form}
    \mathcal{F}(r)=1-A\left\{1 + \mathrm{e}^{-[r/(Br_{500})]^\gamma}\right\},
\end{equation}
parameterised by $A$, $B$ and $\gamma$, when normalised to have zero NTP in the cluster core (i.e. $A=0.50$). This choice neglects any gravitationally-driven NTP in the core. However, such contributions are expected to be small, as supported by tailored simulations of gas turbulence in Perseus' environment. By comparing to idealised simulations of a Perseus-like environment in which turbulence is injected on large scales, to mimic mergers, \citetalias{XRISM_Perseus} found that such gas motions contribute at most $\simeq 20\%$ of the total kinetic energy in Perseus' core. Moreover, the magnetohydrodynamical simulations from \citet{Bellomi2025}, considering the effect of sloshing induced by a sub-cluster merger, measured central gas velocity dispersions of only $\simeq 50$~km~s$^{-1}$ (i.e. $\mathcal{F}\simeq0.4\%$) when AGN jet feedback was switched off.

This fit, Equation \eqref{Nelson2014 form}, does not account for AGN feedback in the core, but provides good fits for the scaling of the gas temperature and entropy at large radii \citep{Sullivan2024}. While these NTP fractions are largely insensitive to different analytical environments \citep[see Figure 3 from][]{Sullivan2024}, here we make a comparison to the environment that most closely resembles that of Perseus;\footnote{This is the idealisation with an NFW dark matter halo (logarithmic dark matter density slope of $\alpha=1$ therein), of concentration $c_{500}=2.5$ (corresponding to $c_{200}\simeq 3.5$), and in hydrostatic equilibrium with a constant-density gas core (logarithmic gas density slope of $\varepsilon=0$ therein, consistent with the X-ray observed profile).} we refer to this as the Perseus-like idealisation. The NTP fraction in this environment is well-described by $(A, B, \gamma)=(0.50, 1.73, 1.38)$ in Equation \eqref{Nelson2014 form}; however, in the following we use the exact form given by \citet{Sullivan2024}.

Compared to this idealisation, we find that Perseus' NTP fraction (using the gas fraction constraints; Section \ref{Section 2.4.3}) is larger by $1.5 \pm 0.33$ and $1.5 \pm 0.36$, at $r_{500}$ and $r_{200}$, respectively, thus breaking self-similarity. These higher NTP levels are consistent with the observed shallowness of Perseus' entropy slope compared to the universal entropy slope. Similar behaviour is evident in simulations, whereby highly accreting clusters have elevated NTP fractions at all radii \citep[see, e.g.][]{Nelson2014}. To extend Perseus' NTP fraction within $r_{500}$, we therefore scale the NTP fraction from \citet{Sullivan2024} in the Perseus-like idealisation by the ratio of $1.5\pm 0.35$. This provides a plausible extrapolation of the NTP fraction from Perseus' outskirts to its central core (where the AGN prediction is made, see Sections  \ref{Section 2.2}-\ref{Section 2.3}).

This overall fit to Perseus' gravitationally-driven NTP fraction is discussed further in Section \ref{Section 3.1}. This NTP fraction profile is related to some non-thermal velocity profile of the gas, by
\begin{equation}\label{turbulent velocity}
    v_\mathrm{nt}(r)= \frac{v_\mathrm{th}(r)}{\sqrt{\frac{1}{\mathcal{F}(r)}-1}},
\end{equation}
which we assume represents gravitationally-induced non-thermal gas motions, i.e. $v_\mathrm{nt,\,grav}(r)$. This non-thermal velocity component is used to represent larger-scale turbulence when determining the total NTP fraction profile (incorporating AGN feedback, see Equation \ref{total non-thermal velocity}).


\subsection{Averaging the results in each of the XRISM bins}\label{Section 2.5}

\subsubsection{The X-ray weighted average NTP fraction}\label{Section 2.5.1}

In the following results (Section \ref{Section 3}), we compare our work to the NTP fractions originally observed by \citetalias{XRISM_Perseus}. Given that our model assumes a single-temperature intracluster medium, these observations are likely to be more comparable to our radially-averaged predictions than the two-temperature reanalysis from \citet{XRISM_Perseus_cold}. We likewise do not make a direct comparison with the spatially-resolved results of \citet{Zhang2026}, as these emphasise the azimuthal dependence of the large-scale NTP profile, whereas our model predicts only a spherically averaged radial profile.

To make this comparison, we project the three-dimensional gas velocity and temperature profiles in each of the corresponding detector regions (composed of $30^\prime{}^\prime\times 30^\prime{}^\prime$ pixels). To quantify the X-ray emission of the gas, we use an emissivity weighting of $n_\mathrm{e}^2\Lambda(T, Z)$, in terms of the cooling function (Section \ref{Section 2.1.2}), which gives an X-ray surface brightness profile of
\begin{equation}
    \Sigma_\mathrm{X}(R) = 2\int _R^\infty n_\mathrm{e}^2(r)\Lambda(T, Z)\frac{r~\mathrm{d}r}{\sqrt{r^2-R^2}},
\end{equation}
at a given projected (i.e. on-sky) radius, $R$. Using this weighting, we determine the X-ray weighted temperature, integrated along the line of sight,
\begin{equation}
    T_\mathrm{los}(R)=\frac{2\int _R^\infty T(r)n_\mathrm{e}^2(r)\Lambda (T, Z) \frac{r~\mathrm{d}r}{\sqrt{r^2-R^2}}}{\Sigma_\mathrm{X}(R)}.
\end{equation}
We note that this emission-weighted temperature does not exactly recover spectroscopic temperatures \citep[see][]{Mazzotta2004}. However, adopting their spectroscopic-like weighting of $n_\mathrm{e}^2 T^{-3/4}$ introduces negligible changes (less than 0.25 percentage points) to the binned NTP fractions that follow. 

In each of the observational bins (six in \citetalias{XRISM_Perseus}), we average these X-ray weighted temperatures over all pixels (each centred on some projected radius, $R_i$) contained in the given detector region, i.e.
\begin{equation}
    \left<T\right>_\mathrm{bin} = \frac{\sum_i T_\mathrm{los}(R_i) \Sigma_\mathrm{X}(R_i) }{\sum_i \Sigma _\mathrm{X}(R_i)}.
\end{equation}

To project the non-thermal velocity along the line of sight, we assume that the gas motions are isotropic, such that $\sigma^2_\mathrm{1D}(r) = v^2_\mathrm{nt}(r)/3$, where $\sigma_\mathrm{1D}$ is the one-dimensional non-thermal velocity. As our model does not distinguish between random and coherent motions, for our fiducial value of $\zeta_\mathrm{nt}=1$, $\sigma_\mathrm{1D}$ represents the one-dimensional gas velocity of all induced motions on all scales, encompassing both turbulence and bulk flows. 

Along the line of sight, the X-ray weighted, one-dimensional square velocity dispersion is
\begin{equation}
    \sigma^2_\mathrm{1D,\,los}(R)=\frac{2\int _R^\infty v_\mathrm{nt}^2(r)n_\mathrm{e}^2(r)\Lambda (T, Z) \frac{r~\mathrm{d}r}{\sqrt{r^2-R^2}}}{3~\Sigma_\mathrm{X}(R)}.
\end{equation}
We use this profile to determine the X-ray weighted average, one-dimensional square velocity dispersion, in each of the observational bins; this is
\begin{equation}
    \left<\sigma^2_\mathrm{1D}\right>_\mathrm{bin} = \frac{\sum_i \sigma^2_\mathrm{1D,\,los}(R_i) \Sigma_\mathrm{X}(R_i) }{\sum_i \Sigma _\mathrm{X}(R_i)}.
\end{equation}
Using these values, we then determine the corresponding X-ray weighted average NTP fraction, along the line of sight direction, which is given by
\begin{equation}\label{binned NTP}
    \left<\mathcal{F}\right>_\mathrm{bin} = \frac{\left<\sigma_\mathrm{1D}^2\right>_\mathrm{bin}}{\frac{k_\mathrm{B}}{\mu m_\mathrm{p}}\left<T\right>_\mathrm{bin} + \left<\sigma_\mathrm{1D}^2\right>_\mathrm{bin}}.
\end{equation}

In contrast to our model, the line widths measured by \citetalias{XRISM_Perseus} only probe gas motions on scales smaller than the effective line of sight length of the emitting gas; motions on larger scales, which are coherent across the gas, instead shift the observed emission lines. These larger-scale motions may include both turbulent eddies and coherent bulk flows. The observational analogue of our non-thermal velocity for $\zeta_\mathrm{nt}=1$ is therefore approximated by the effective velocity, $\sigma^2_\mathrm{eff} =3\sigma_\mathrm{obs}^2 + v_\mathrm{bulk}^2$, combining the observed line of sight velocity dispersion, $\sigma_\mathrm{obs}$, with the observed bulk velocity, $v_\mathrm{bulk}$, relative to NGC 1275 \citep[following][]{Hitomi2018, XRISM_Abell2029_outskirts}. Here, isotropy is assumed for the velocity dispersion, whilst the bulk velocity is treated as a directional quantity. As both quantities include all of the observed gas motions, irrespective of their scale, comparing $\sigma_\mathrm{eff}$ with our fiducial predictions provides a more like-for-like comparison of the total gas kinematics.

We compute the $\sigma_\mathrm{eff}$ values from Extended Data Table 1 of \citetalias{XRISM_Perseus}, and compare our results to their corresponding NTP fractions, when replacing $\langle \sigma^2_\mathrm{1D}\rangle_\mathrm{bin}$ with $\sigma_\mathrm{eff}^2/3$ in Equation \eqref{binned NTP}, using their measured temperatures and propagating uncertainties. Including bulk velocities raises the NTP fractions reported by \citetalias{XRISM_Perseus} by 0.1-1.2 percentage points. These values remain approximate: projection effects may bias $v_\mathrm{bulk}$, and, as for our model, some of the coherent motion it traces may not sustain NTP, analogous to $\zeta_\mathrm{nt}<1$.

\section{The non-thermal pressure profiles}\label{Section 3}

We now present our results for the NTP fraction profile of Perseus. In Section \ref{Section 3.1}, using only large-scale predictions, we present the possible NTP fraction when there is no AGN-induced gas motion. Then, in Section \ref{Section 3.2}, we add in the predictions of the AGN model, presenting the NTP fractions that arise when simulating jet outbursts from Perseus' N and S inner cavities. In Section \ref{Section 3.3}, we present the average NTP fraction for a two-sided outburst, when combining the N and S inner cavity predictions. In Section \ref{Section 3.4}, we investigate how different assumptions about Perseus' AGN history, when introducing variability in its possible recent jet powers and active ages, propagate uncertainties into the NTP fraction profile. In each of these sections, we compare directly to the \citetalias{XRISM_Perseus} observations. In Section \ref{Section 3.5}, we explore the potential evolution of the induced kinetic energy and the resulting uncertainties in our predicted NTP fractions, and finally, in Section \ref{Section 3.6}, we compare the results of our semi-analytical model to the hydrodynamical simulations of \citet{Bellomi2025}.

\subsection{Predictions with no AGN contribution}\label{Section 3.1}

\begin{figure}
    \centering
    \includegraphics[width=0.5\textwidth]{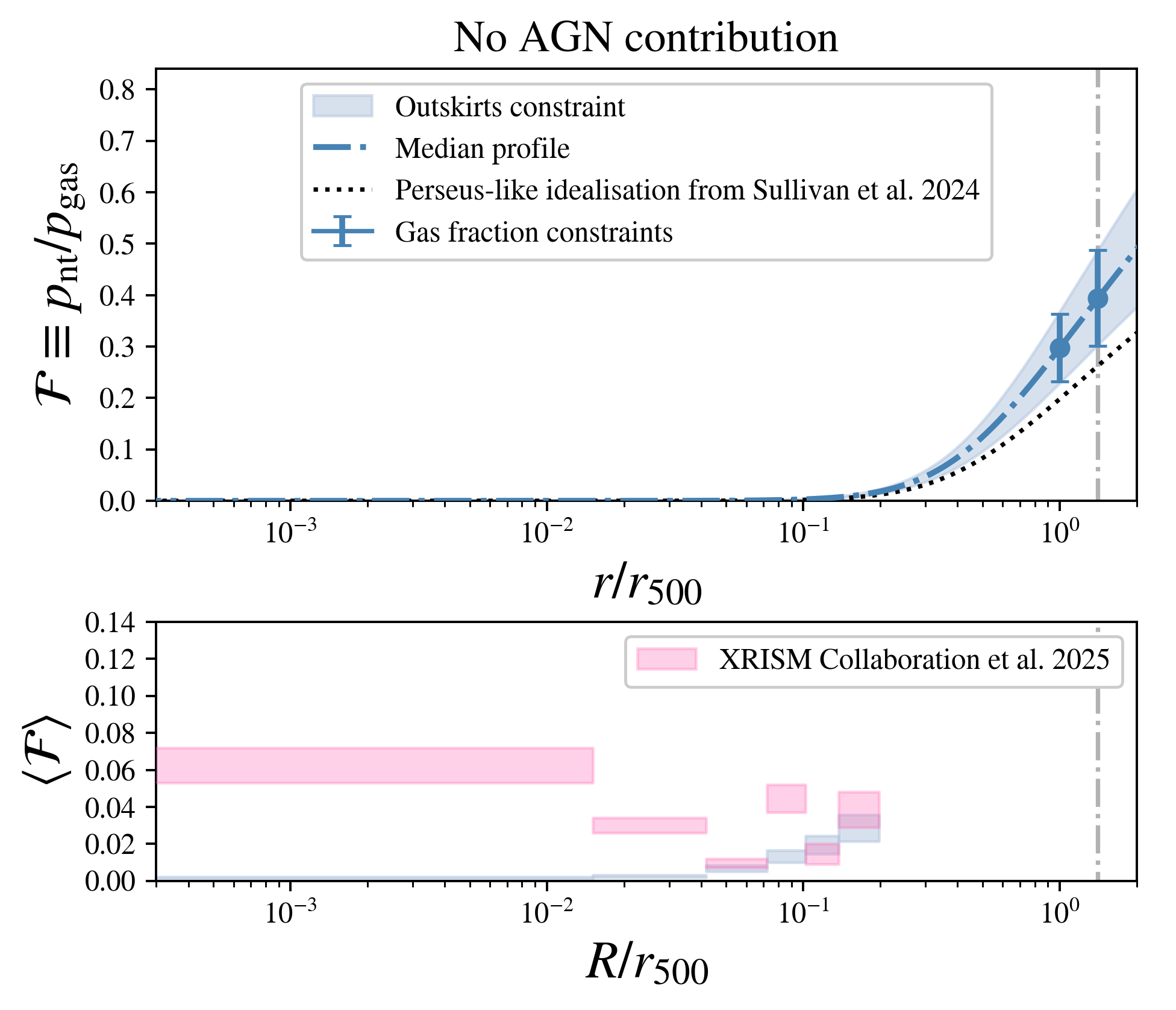}
    \caption{\textbf{No AGN prediction.} \textit{Top panel:} The NTP fraction, $\mathcal{F} \equiv p_\mathrm{nt}/p_\mathrm{gas}$, induced in the Perseus cluster, as a function of scaled halocentric radius, $r/r_{500}$, predicted using our outskirts model (Section \ref{Section 2.4}) and no AGN component. The dash-dotted line corresponds to the median profile, and the shaded region corresponds to parameter uncertainty propagation in the model. The grey vertical dash-dotted line indicates $r_{200}$. The NTP fraction calibrations we use, from the gas fraction constraints at $r_{500}$ and $r_{200}$, are indicated by the blue error bars. The black dotted line is the self-similar analytical NTP fraction profile from \citet{Sullivan2024} in their most Perseus-like environment. 
    \textit{Bottom panel:} The X-ray weighted, line of sight projection of the above profile, as a function of the dimensionless projected radius, $R/r_{500}$, when averaged in each of the six bins used by \citetalias{XRISM_Perseus}; their NTP fraction observations are shown in pink.}
    \label{Fig - Perseus NTP outskirts}
\end{figure}

\begin{figure*}
    \centering
    \includegraphics[width=\textwidth]{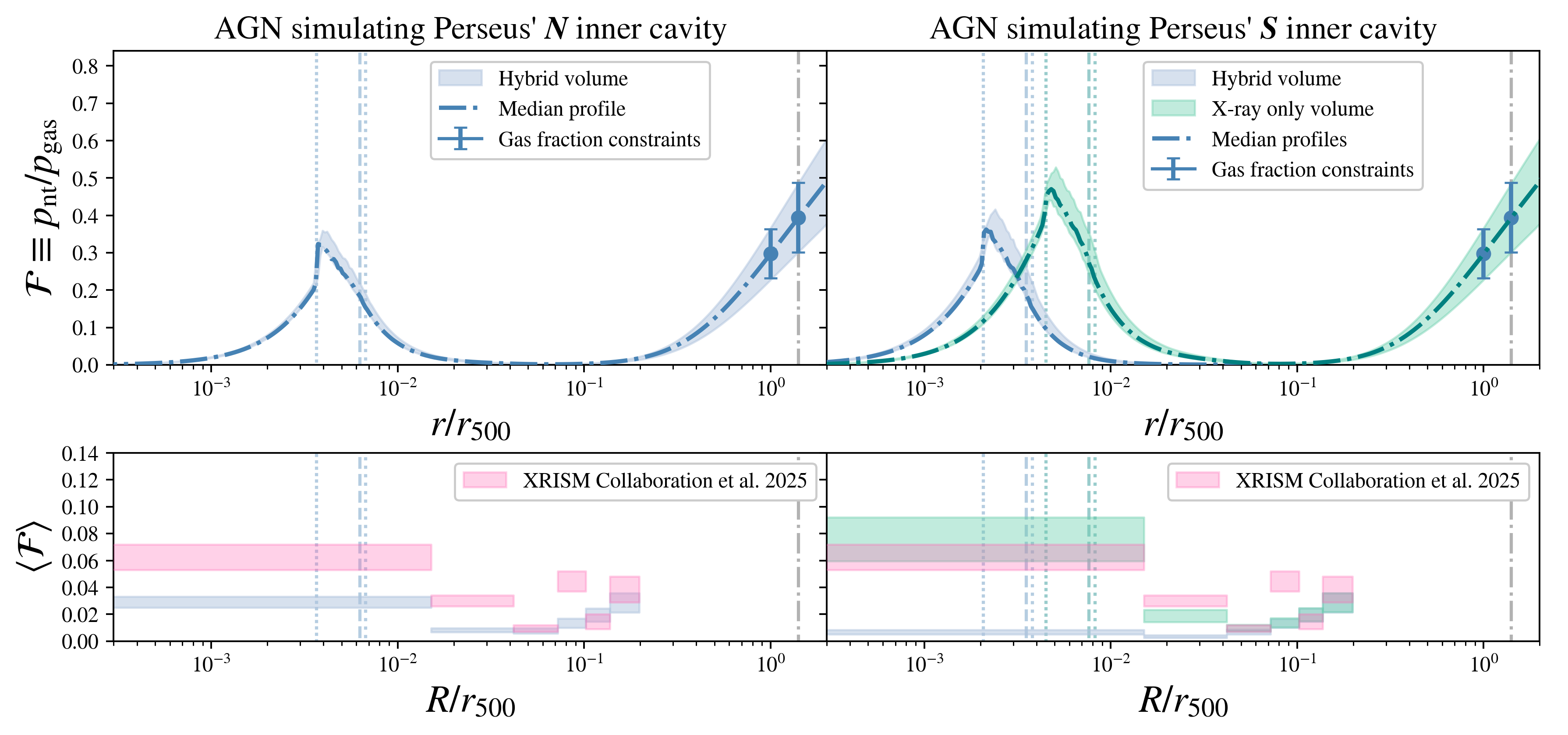}
    \caption{\textbf{AGN predictions.} \textit{Top panels:} The NTP fraction, $\mathcal{F} \equiv p_\mathrm{nt}/p_\mathrm{gas}$, induced in the Perseus cluster, as a function of scaled halocentric radius, $r/r_{500}$, predicted when adding our AGN predictions (Sections \ref{Section 2.2}-\ref{Section 2.3}) to the profile in Figure \ref{Fig - Perseus NTP outskirts}. The AGN model is run for simulations calibrated to the jet power and active age of Perseus' North inner cavity (left panel) or South inner cavity (right panel), with the latter run using two different calibrations, using either an X-ray/radio hybrid volume with a potential relic excised (in blue) or an X-ray only volume (in teal). The dash-dotted lines correspond to the total median profiles, and the shaded regions correspond to the combination of parameter uncertainty propagation for the outskirts model, and $16^\mathrm{th}$-$84^\mathrm{th}$ percentile ranges for the AGN model. The densely dotted, dashed and dotted vertical lines indicate the median size of the shocked shell minor axis, lobe and bow shock, respectively, at the end of the active phase in each cavity, as modelled by RAiSE. Other details are the same as Figure \ref{Fig - Perseus NTP outskirts}.
    \textit{Bottom panels:} The X-ray weighted, line of sight projection of the above profiles, as a function of the dimensionless projected radius, $R/r_{500}$, when averaged in each of the six bins used by \citetalias{XRISM_Perseus}; their NTP fraction observations are shown in pink.}
    \label{Fig - Perseus NTP inner cavities}
\end{figure*}

Our prediction for Perseus' NTP fraction using only the outskirts model from Section \ref{Section 2.4}, with no AGN contribution included, is shown by the blue shaded region in Figure \ref{Fig - Perseus NTP outskirts}. The dash-dotted line corresponds to the median NTP fraction profile, and the range corresponds to the uncertainty propagated from the gas fraction calibration, as described in Section \ref{Section 2.4.3}. We compare this NTP fraction profile, weighted and averaged along the line of sight, directly to the \citetalias{XRISM_Perseus} observations in the lower panel of this figure, which we discuss below.

This outskirts model is unable to explain the two inner-most NTP fractions measured by \citetalias{XRISM_Perseus}, inside Perseus' central 55~kpc. This is expected if the AGN is generating NTP, as this region coincides with Perseus' observed inner cavities and X-ray ripples \citep{Fabian2003}. Further out, within 55-94~kpc, we predict $\left<\mathcal{F}\right> \simeq$~0.5-1$\%$, which is in good agreement with the value observed by \citetalias{XRISM_Perseus}; this suggests that the observed value corresponds to the floor of Perseus' gravitationally-driven turbulence cascade.

Within 94-133~kpc, the NTP fraction spike reported by \citetalias{XRISM_Perseus} is significantly higher than our predicted value of $\left<\mathcal{F}\right>\simeq$~1-1.5$\%$. This discrepancy is likely due to the presence of a sloshing cold front. Perseus exhibits two prominent cold fronts -- an inner and an outer -- visible as large spiral structures in its X-ray images, which \citetalias{XRISM_Perseus} uses to define the outer boundaries of their second and fourth central-most bins. Although cold fronts preserve approximate thermal pressure equilibrium across their boundary \citep[e.g.][]{MarkevitchVikhlinin2007}, the sloshing of gas can generate both coherent bulk motions and small-scale velocity dispersions. Bulk flows are expected to be predominantly tangential \citep{Keshet2010}, such that their line of sight component depends on the viewing angle. Turbulence will be generated at the interface through Kelvin-Helmholtz instabilities, and its contribution to the velocity dispersion is instead expected to be robust to changes in viewing angle \citep[e.g.][]{Bellomi2025}.

Consistent with this picture, \citetalias{XRISM_Perseus} measured sharp drops in the observed velocity dispersion across both cold fronts, as well as changes of $\simeq 100$~km~s$^{-1}$ in the bulk velocity. These features are thus consistent with localised, anisotropic perturbations driven by sloshing, which our spherically-averaged model of the background NTP distribution is not expected to capture. This provides a natural explanation for the elevated NTP fraction observed within 94-133~kpc, and potentially also within 20-55~kpc. However, we defer the discussion of this inner cold front until after accounting for the AGN contribution in Section \ref{Section 3.2} below.

In the two distant-most bins, covering 133-258~kpc, we find strong agreement between our model and the NTP fractions observed by \citetalias{XRISM_Perseus}. We predict $\left<\mathcal{F}\right>\simeq$~1.5-2.5$\%$ within 133-179~kpc, and $\left<\mathcal{F}\right>\simeq$~2-3.5$\%$ within 179-258~kpc. This region marks the onset of the steep rise in the NTP fraction, which we attribute entirely to gravitational processes, such as mergers and accretion, increasing toward the outskirts.

At $r_{500}$ and $r_{200}$, this prediction gives an independent estimate for Perseus' halo mass, by accounting for the NTP contribution to its hydrostatic equilibrium balance. We thus predict that Perseus will have a hydrostatic bias of $b\simeq 22.1 \pm 6.5\%$ at $r_{500}$ and $b\simeq 32.5 \pm 9.2\%$ at $r_{200}$, when its enclosed hydrostatic mass is estimated using only its X-ray observed profiles. These biases imply that Perseus' true halo mass is $M_{500}\simeq(7.05\pm 0.59) \times 10^{14}~\mathrm{M}_\odot$ at $r_{500}$ and $M_{200}\simeq(9.65\pm 1.32)\times 10^{14}~\mathrm{M}_\odot$ at $r_{200}$. These masses are, expectedly, larger than available hydrostatic mass estimates in the literature \citep[e.g.][]{Matsushita2026}, as well as the halo mass estimate used earlier in this work, $M_{500}=5.89\times 10^{14}~\mathrm{M}_\odot$ \citep[from the $r_{500}$ value;][]{Urban2014}.

\subsection{Predictions simulating the N and S inner cavity outbursts}\label{Section 3.2}

We now include the NTP generated by Perseus' current AGN activity. We do this by simulating $N=50~000$ Monte Carlo realisations from the probability distributions of the jet powers for Perseus' N and S inner cavities, detailed in Section \ref{Section 2.3.3}, and using the fixed active ages detailed in Section \ref{Section 2.3.2} (these inputs are as summarised in Table \ref{Table - Cavity simulations}). We follow the method detailed in Section \ref{Section 2.2} to determine the non-thermal velocity for each simulation, at each radius of the cluster. 

For these outburst simulations, we determine their kinetic energy coupling efficiency, i.e. the fraction of total mechanical jet energy imparted on the gas as kinetic energy,
\begin{equation}\label{kinetic energy coupling efficiency}
    \eta_\mathrm{kin} \equiv \frac{E_\mathrm{kin}}{Q_\mathrm{jet}t_\mathrm{on}},
\end{equation}
where $E_\mathrm{kin}$ is the total kinetic energy attained by the ICM (in one hemisphere), calculated from the kinetic velocity in Equation \eqref{velocity kick} as
\begin{equation}\label{ICM kinetic energy}
    E_\mathrm{kin}=\pi \int_0^\infty r^2\left[f_\mathrm{jet}(r)+f_\mathrm{bubble}(r)\right]\rho _\mathrm{gas}(r)v_\mathrm{kin}^2(r)~\mathrm{d}r.
\end{equation}
This energy includes the kinetic energy of all induced gas motions, regardless of whether they sustain NTP, and is therefore independent of $\zeta_\mathrm{nt}$. As such, this coupling efficiency cannot be compared directly with the kinetic energy inferred from observed velocity dispersions alone. For the N inner cavity, we find $\eta_\mathrm{kin} \simeq 8.2^{+1.2}_{-0.1}\%$, and for the S inner cavity, either $\eta_\mathrm{kin} \simeq 9.0^{+2.1}_{-0.4}\%$ (using the hybrid volume) or $\eta_\mathrm{kin} \simeq 14.7^{+3.1}_{-1.2}\%$ (using the X-ray only volume). These values are consistent with those predicted in hydrodynamical simulations \citep[of the order 10-20$\%$; see][]{BourneSijacki2017, Bourne2021, Maragkakis2026}.

After combining these AGN-induced non-thermal velocities with the gravitationally-induced non-thermal velocities from Figure \ref{Fig - Perseus NTP outskirts}, we calculate the distribution of total NTP fractions. These NTP fraction profiles are shown in Figure \ref{Fig - Perseus NTP inner cavities}, with the left and right panels corresponding to the N and S inner cavity simulations, respectively; for the latter, we show the results for both the hybrid and X-ray only volumes. The dash-dotted lines again correspond to the overall median profiles, and the shaded regions represent the combination of $16^\mathrm{th}$-$84^\mathrm{th}$ percentile ranges from the AGN model with the uncertainties of the outskirts model in Figure \ref{Fig - Perseus NTP outskirts}. The median size of the lobes, modelled by RAiSE, is $R_\mathrm{lobe}\simeq 8.2$~kpc for the N cavity, and either $R_\mathrm{lobe}\simeq 4.6$~kpc (using the hybrid volume) or $R_\mathrm{lobe}\simeq 10$~kpc (using the X-ray only volume) for the S cavity; these lengths are indicated by the vertical dashed lines in each panel. The vertical dotted lines, slightly larger in extent, correspond to the median size of the bow shocks; the vertical densely dotted lines indicate the median size of the shocked shell minor axes. We compare the NTP fractions induced by each simulation, weighted and averaged along the line of sight, to the \citetalias{XRISM_Perseus} observations in the lower panels of this figure.

Within the extent of the lobes, our AGN model predicts a large NTP fraction spike in all simulations. Along the median profiles, these spikes reach $\mathcal{F} \simeq 32.3\%$ for the N cavity, and either $\mathcal{F} \simeq 36.2\%$ (using the hybrid volume) or $\mathcal{F} \simeq 47.0\%$ (using the X-ray only volume) for the S cavity. These spikes are likely to be dampened or obscured by Perseus' brightest cluster galaxy, NGC 1275, which we have not modelled. This cD-type galaxy has radial filaments of cold molecular gas concentrated within $\simeq 8$~kpc of the galaxy's centre, mostly spread along the East-West direction, and with a central inner filament extending to a galactocentric radius of $\simeq 1.5$~kpc \citep{Lim2008}. Inside this dense core, jet feedback may be suppressed; however, this region contributes negligibly to the X-ray weighted average NTP fractions shown in the lower panels, and thus will not impact our comparison with the \citetalias{XRISM_Perseus} observations.

Beyond the central galaxy, the NTP fraction profiles begin decreasing with halo radius, which along the median profiles reach $\mathcal{F} \simeq 18.1\%$ at the edge of the N lobe, and either $\mathcal{F}\simeq 18.5\%$ (using the hybrid volume) or $\mathcal{F}\simeq 27.0\%$ (using the X-ray only volume) at the edge of the S lobe. Within the central bin observed by \citetalias{XRISM_Perseus}, corresponding to the central 20~kpc, we find $\left<\mathcal{F}\right>\simeq$~2.5-3.5$\%$ in the N cavity, and either $\left<\mathcal{F}\right>\simeq$~0.5-1$\%$ (using the hybrid volume) or $\left<\mathcal{F}\right>\simeq$~6-9$\%$ (using the X-ray only volume) in the S cavity. In this region, the \citetalias{XRISM_Perseus} observations appear to favour jet outbursts with powers above those used for the N cavity, and within the mid-to-lower range of powers used for the X-ray only S cavity simulation, when assuming a constant jet power history. The S cavity simulation using the hybrid volume, in contrast, appears to be a poor proxy of the jet power of Perseus' recent outbursts. Upon investigation, we find that, assuming our fiducial ablation rate, jet outbursts with an active age of 2.8~Myr and $Q_\mathrm{jet}\simeq$~(1-1.2)$\times 10^{38}$~W map directly to the central 20~kpc \citetalias{XRISM_Perseus} observation.

In the second central-most bin, within 20-55~kpc, we find that too little NTP, only $\left<\mathcal{F}\right>\simeq$~0.5-1$\%$, is being transported beyond the lobes in the N cavity simulation, compared to that observed by \citetalias{XRISM_Perseus}. When simulating the S cavity using the X-ray only volume, we find $\left<\mathcal{F}\right>\simeq$~1.5-2.5$\%$ in this same region, which is almost consistent with the lower bound of these observations. These results suggest that AGN feedback is inefficient beyond the cluster core. This is in good agreement with hydrodynamical simulations of Perseus-like clusters, which show that turbulent heating induced by jet feedback is insignificant on scales larger than approximately 20~kpc \citep{Martizzi2019}. This deficit is comparable to the systematic uncertainty set by the bubble ablation rate (Section \ref{Section 2.2.5}); otherwise, non-AGN-related turbulence (e.g. sloshing cold fronts) may be required to explain the \citetalias{XRISM_Perseus} observation in this 20-55~kpc bin. We return to this point in Section \ref{Section 3.3} below. For our fiducial ablation rate, the majority of the bubble heating occurs on the scale of a few tens of kpc, which validates our earlier assumption (Section \ref{Section 2.2.6}) that bubbles pancake only after depositing most of their energy \citep[this occurs on much larger scales, see e.g.][]{Churazov2001}.

By the third central-most bin, within 55-94~kpc, the NTP fraction is beyond the influence of the AGN, and aligns with the floor of the gravitationally-induced turbulence. This region thus sets a transition point between AGN and gravitationally-induced NTP. We predict that in this region, Perseus is effectively in a purely thermal hydrostatic equilibrium state. Beyond this region, and in the distant-most bins observed by \citetalias{XRISM_Perseus}, Perseus' NTP fraction is not influenced by its AGN, and remains as described in Section \ref{Section 3.1}.

\begin{figure*}
    \centering
    \includegraphics[width=0.8\textwidth]{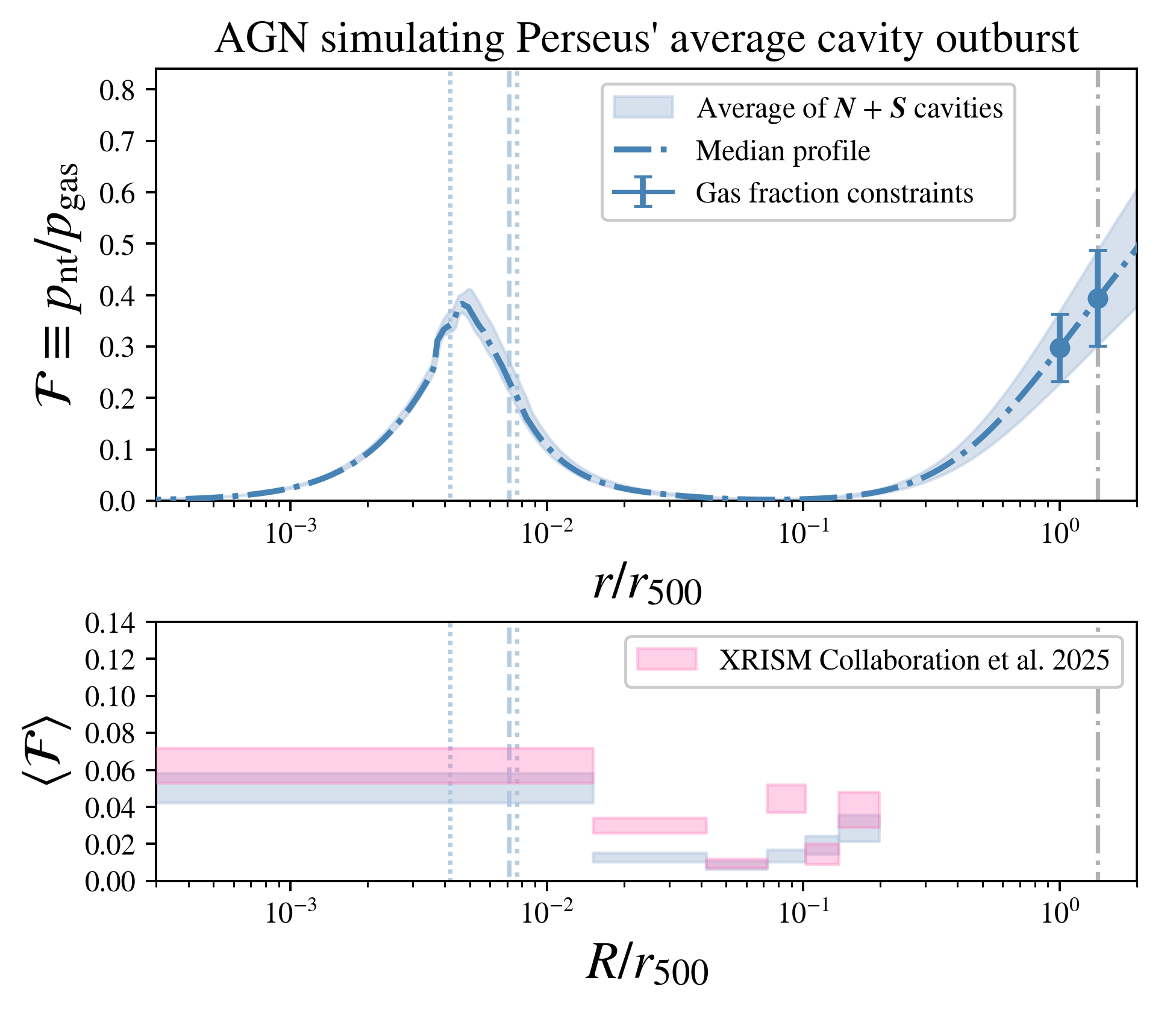}
    \caption{\textbf{Key result.} \textit{Top panel:} The NTP fraction, $\mathcal{F} \equiv p_\mathrm{nt}/p_\mathrm{gas}$, induced in the Perseus cluster, as a function of scaled halocentric radius, $r/r_{500}$, predicted when adding our AGN prediction simulating Perseus' average two-sided outburst (Section \ref{Section 3.3}), to the profile in Figure \ref{Fig - Perseus NTP outskirts}. Other details are the same as Figure \ref{Fig - Perseus NTP inner cavities}. 
    \textit{Bottom panel:} The X-ray weighted, line of sight projection of the above profile, as a function of the dimensionless projected radius, $R/r_{500}$, when averaged in each of the six bins used by \citetalias{XRISM_Perseus}; their NTP fraction observations are shown in pink.}
    \label{Fig - Perseus NTP two-sided outburst}
\end{figure*}

\begin{figure*}
    \centering
    \includegraphics[width=\textwidth]{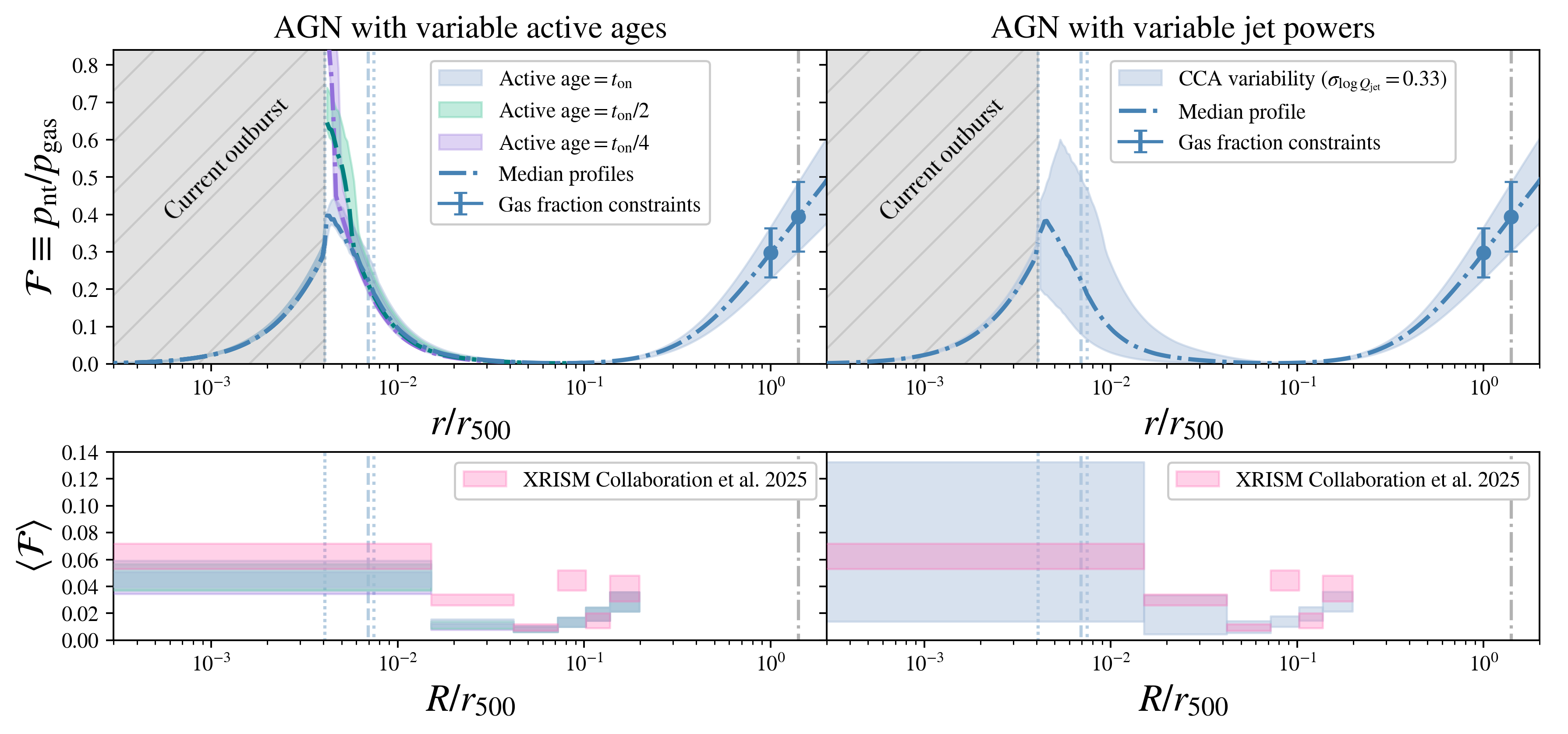}
    \caption{\textbf{AGN variability predictions.} \textit{Top panel:} The NTP fraction, $\mathcal{F} \equiv p_\mathrm{nt}/p_\mathrm{gas}$, induced in the Perseus cluster, as a function of scaled halocentric radius, $r/r_{500}$, predicted when adding our AGN predictions with outburst variability (Section \ref{Section 3.4}), simulating either variability in Perseus' recent active ages (left panel), or recent jet powers (right panel), to the profile in Figure \ref{Fig - Perseus NTP outskirts}. The active ages considered are $1/2$ (in teal) and $1/4$ (in purple) of Perseus' observed active age, $t_\mathrm{on} = 2.8$~Myr. The jet power variability considers a distribution of powers consistent with that expected in chaotic cold accretion (CCA). In the grey shaded, hatched region, corresponding to $r\leq R_\mathrm{shock~minor}$, we constrain the NTP fraction to be that predicted by Perseus' current outburst, from Figure \ref{Fig - Perseus NTP two-sided outburst}. Other details are the same as Figure \ref{Fig - Perseus NTP inner cavities}. 
    \textit{Bottom panel:} The X-ray weighted, line of sight projection of the above profiles, as a function of the dimensionless projected radius, $R/r_{500}$, when averaged in each of the six bins used by \citetalias{XRISM_Perseus}; their NTP fraction observations are shown in pink.}
    \label{Fig - Perseus NTP recent outbursts}
\end{figure*}

\subsection{Predictions for the average two-sided outburst}\label{Section 3.3}

We now consider a combination of the N and S inner cavities to estimate Perseus' NTP fraction, noting that the observations from \citetalias{XRISM_Perseus} lie on the NW axis sited between these cavities. By computing the radially-averaged non-thermal velocity across the N and S inner cavities, we determine the radially-averaged NTP fraction induced by the two-sided jet outburst. We choose to combine the N cavity result with the S cavity using the X-ray only volume; we reason this estimate is more likely to describe the total heating in the S cavity.

For this average two-sided outburst, the kinetic energy coupling efficiency is $\eta_\mathrm{kin} \simeq 11.8^{+1.6}_{-0.8}\%$. The resulting NTP fraction profile is shown in Figure \ref{Fig - Perseus NTP two-sided outburst}, as a median and $16^\mathrm{th}$-$84^\mathrm{th}$ percentile. This average profile is consistent with the \citetalias{XRISM_Perseus} observation in the central 20~kpc, as expected, given that the average jet power of the two inner cavities, $Q_\mathrm{jet}\simeq 8.7^{+2}_{-0.4}\times 10^{37}$~W, is consistent within its uncertainties with the lowest jet powers that reproduce this central NTP fraction for our fiducial ablation rate (the range $Q_\mathrm{jet}\simeq$~(1-1.2)$\times 10^{38}$~W, as discussed in Section \ref{Section 3.2}). As our active ages are upper limits (Section \ref{Section 2.3.2}), and our cavity jet powers are thus lower limits, a modestly higher jet power would be expected. We further note that the AGN heating mechanisms considered in our model do not allow the current outburst to influence the NTP in much of the region probed by \citetalias{XRISM_Perseus} (i.e. beyond the lobes of this outburst, which are $\simeq 8$-$10$~kpc in size), and therefore the consistency of the average jet power profile with the \citetalias{XRISM_Perseus} observations is indicative that the previous few outbursts likely had comparable energetics. 

In the second central-most bin, in the region 20-55~kpc, the NTP fraction remains lower than the \citetalias{XRISM_Perseus} observation. This inconsistency could be attributed to the systematic uncertainty in the bubble ablation rate (Section \ref{Section 2.2.5}), or to Perseus' inner cold front, as the difference between the predicted and observed NTP fraction is similar to that seen in the bin containing the outer cold front. However, the simulations by \citet{Bellomi2025} predict that sloshing is inefficient at producing turbulence in Perseus' X-ray bright core, hinting that additional physics may be needed. This 20-55~kpc region also coincides with the most turbulent cold gas identified by \citet{XRISM_Perseus_cold}, which, when disentangled, lowers the observed NTP fraction in the hot gas phase, making it more comparable to the value found in our work. 

These possibilities are challenging to confidently disentangle from other possible drivers of increased turbulence in Perseus' gas medium. In particular, we have yet to consider the possibility of variations in Perseus' AGN outburst history relative to the energetics of Perseus' inner cavities. To address this in more detail, below we investigate how AGN outburst variability drives uncertainties in the predicted NTP fraction. 

\subsection{Predictions when simulating outburst variability}\label{Section 3.4}

As evident from the results discussed above, our NTP fraction predictions are sensitive to the assumed properties of Perseus' cavity outbursts. Variability in past outbursts (e.g. higher-powered or longer-lived outbursts) may introduce significant changes to our predictions beyond the extent of Perseus' inner cavities. We hereafter assume that the inner cavities constrain the NTP fraction for $r\leq R_\mathrm{shock~minor}$, and that variability in recent jet outbursts contributes to the NTP fraction profile in the region $r > R_\mathrm{shock~minor}$. As the power and duration of Perseus' ghost cavities are challenging to constrain, we must instead use theoretical outburst variabilities, detailed below, which we assume to approximate Perseus' possible recent outburst history. We then run our AGN model following the same methodology as outlined earlier.

Jet outburst durations are expected to vary, with typical events dominated by short-lived episodes \citep{Hardcastle2019, Shabala2020, Quici2025}. To investigate the dependence of our results on shorter-lived outbursts, we run our AGN model at Perseus' average inner cavity jet power, $Q_\mathrm{jet}\simeq 8.7^{+2}_{-0.4}\times 10^{37}$~W, when considering three different active ages: $t_\mathrm{on}=2.8$~Myr, and those lasting $1/2$ and $1/4$ of this duration. The NTP fractions due to these active age variations are shown in the left panels of Figure \ref{Fig - Perseus NTP recent outbursts}. The grey shaded, hatched region corresponds to $r\leq R_\mathrm{shock~minor}$; below this radius the NTP fraction profile is constrained by its current outburst (i.e. the profile with $t_\mathrm{on}=2.8$~Myr; see Figure \ref{Fig - Perseus NTP two-sided outburst}).\footnote{The minor difference between the profiles in these figures is due to Figure \ref{Fig - Perseus NTP two-sided outburst} using the average non-thermal velocity induced by Perseus' N and S cavities, when simulated separately, whereas in Figure \ref{Fig - Perseus NTP recent outbursts}, we simulate the AGN only once, at the average jet power of these cavities.} As before, we present the median and $16^\mathrm{th}$-$84^\mathrm{th}$ percentile profiles. The comparison with the \citetalias{XRISM_Perseus} observations is shown in the lower panel.

For the simulations run with shorter active ages, the jets in the simulation switch off earlier, producing smaller jet volumes and subsequently larger peaks in the NTP fraction toward smaller radii. These differences are significant in the region between $R_\mathrm{shock~minor}$ and $R_\mathrm{shock}$; however, beyond this any differences in the profiles are negligible. This corresponds to minimal variation when projecting and averaging the NTP fraction profiles in the \citetalias{XRISM_Perseus} bins. Shorter active ages than those considered here, of order $ 1/10$ of $t_\mathrm{on}=2.8$~Myr, deposit most of their energy at even smaller radii, producing no signature in the NTP fraction beyond the region constrained by the current outburst. These results suggest that shorter-lived outbursts in Perseus' AGN history are unlikely to drive changes in its predicted NTP fraction.

To model variability in recent jet powers, we assume that the power of each outburst is directly proportional to the black-hole accretion rate, and that the statistics of the black-hole accretion rate are governed by chaotic cold accretion \citep[CCA;][]{Gaspari2013, Gaspari2017}. We highlight that we otherwise make no assumption about the potential accretion mechanism of Perseus, as this feature is not required for our simulations. In this assumption, we expect that the jet power statistics follow that of the black-hole accretion rate, giving a log-normal (LN) distribution of jet powers with $\sigma_{\log Q_\mathrm{jet}}= 0.33$ in log W \citep{Gaspari2017}. Of note, hydrodynamical simulations that model cold gas accretion with jet-modulated heating have explicitly obtained similar jet power variability \citep[see, e.g.][]{YangReynolds2016}. We centre this LN distribution on $\mu _{\log Q_\mathrm{jet}} = 37.94$ in log W, corresponding to Perseus' average inner cavity power.

We run our AGN model for this jet power distribution, assuming a fixed active age of $t_\mathrm{on}=2.8$~Myr. The kinetic energy coupling efficiency over this range of outbursts is $\eta_\mathrm{kin} \simeq 10.9^{+11.9}_{-5.1}\%$. We show the resulting NTP fractions in the right panels of Figure \ref{Fig - Perseus NTP recent outbursts}. As before, the grey shaded, hatched region corresponds to $r \leq R_\mathrm{shock~minor}$. When compared to the left panels of Figure \ref{Fig - Perseus NTP recent outbursts}, we see that significant changes to the NTP fraction profile are maintained at higher cluster radii over this outburst variability. This indicates that, excluding the region constrained by Perseus' current outburst, the jet power of its recent outbursts is the main driver of its central NTP fraction; the active age of these outbursts plays only a minor role.

In the central 20~kpc, we find that this jet power variability corresponds to a significant range of NTP fractions, of $\left<\mathcal{F}\right>\simeq$~1.5-13$\%$, which includes NTP fractions significantly larger than those observed by \citetalias{XRISM_Perseus}. This suggests that there has not been an immediately recent (i.e. in the last one or two AGN lifecycles) outburst with a significantly higher jet power than the current outburst, as otherwise it would have left a signature in this central 20~kpc bin. When comparing to the second central-most observation from \citetalias{XRISM_Perseus}, within 20-55~kpc, we find that this jet power variability encompasses the observed NTP fraction range, predicting values within $\left<\mathcal{F}\right>\simeq$~0.5-3.5$\%$. This may suggest that Perseus' previous outbursts, now depositing their energy as bubbles, and contained within Perseus' plausible outburst history, could explain the observed NTP fraction in this region, without considering the sloshing cold front. This interpretation is also supported by the location of Perseus' NW ghost cavity, which falls within this 20-55~kpc bin, and may induce locally-enhanced gas motions relative to our radially averaged predictions.

\subsection{The evolution of the induced kinetic energy}\label{Section 3.5}

The model presented in this work predicts the amount of kinetic energy induced in the ICM by successive AGN outbursts, but it does not capture how this energy subsequently evolves and dissipates. This introduces two main uncertainties to our predicted NTP fractions: how much of the induced kinetic energy sustains NTP in the ICM (i.e. the parameter $\zeta_\mathrm{nt}$) and over what timescale the non-thermal gas motions dissipate.

After injection by the AGN jet or bubble, the induced kinetic energy and NTP may evolve through several channels. Kinetic energy in compressible motions may be thermalised at shock fronts or carried beyond the cluster core by sound waves \citep[e.g.][]{YangReynolds2016}, whereas turbulence will be dissipated locally over some dissipation timescale. Gravity waves, driven by buoyancy forces, may also contribute to incompressible gas motions, although these are expected to be only weakly excited by AGN activity \citep{YangReynolds2016}. Further, fluid instabilities will mix the rising bubble with the ICM, eventually thermalising its remaining energy; we assume this is captured by the bubble's ablation.

Of these channels, energy thermalised at shock fronts or carried beyond the core by sound waves would not contribute to the NTP observed by \citetalias{XRISM_Perseus}, nor would any large coherent motions beyond the scale of the radial shell. These cases together correspond to $\zeta_\mathrm{nt}<1$ in Equation \eqref{non-thermal velocity}. In the central 20~kpc bin, reducing $\zeta_\mathrm{nt}$ from our fiducial value $(\zeta_\mathrm{nt}=1)$ implies that a higher jet power is needed to reproduce the observed NTP fraction. If only half of the induced kinetic energy sustained NTP $(\zeta_\mathrm{nt}\simeq 0.5)$, the required jet powers would increase to $Q_\mathrm{jet}\simeq$~(1.5-1.8)~$\times 10^{38}$~W, approximately twice Perseus' average inner cavity power. As our cavity jet powers are lower limits, this would require Perseus' active age (Section \ref{Section 2.3.2}) to be approximately half of our estimate. The observations thus favour $\zeta_\mathrm{nt}$ of order unity, although lower values cannot be excluded. The kinetic energy coupling efficiency is unaffected at a fixed jet power, as it describes the total kinetic energy (regardless of its channel) coupled to the ICM.

The predicted NTP also depends on the dissipation timescale of the non-thermal gas motions, particularly those generated during the buoyant rise of Perseus' bubbles. In this work, we have assumed that this dissipation timescale is of the order of the AGN lifecycle; if this timescale were longer, more than one bubble could contribute energy at each radial location in the cluster. This will be unimportant in the initial shock-heated region, as the jet is likely to replace the gas motions induced by previous outbursts within the shared volume. At larger radii, however, if bubbles travel along different radial axes, they will induce gas motions in previously undisturbed regions of the cluster. This would effectively stack the predicted NTP in the radially-averaged profile, wherever the dissipation timescale is longer than the AGN lifecycle (in this work, $t_\mathrm{life}\simeq 9.2$~Myr). Future constraints on the power of Perseus' ghost cavities and the turbulence expected across its cold fronts will be crucial for disentangling these timescale uncertainties. We leave further discussion for future work.

Finally, we note that these predictions only include motion-driven, kinetic NTP. In Perseus' core, magnetic and cosmic-ray pressures may be comparable to the NTP sustained by Perseus' AGN-driven gas motions; these additional pressure terms would then add to the total pressure support of the ICM. Although the cosmic-ray content in Perseus' core remains poorly constrained \citep{Ahnen2016}, these additional terms would not manifest as gas motions, thus not impacting our comparisons with the line-broadening measurements of \citetalias{XRISM_Perseus}.

\subsection{Comparison with hydrodynamical simulations}\label{Section 3.6}

The semi-analytical framework we have developed in this work simplifies the physics of AGN jet and bubble feedback. As such, we now briefly compare our results with the sophisticated, albeit limited in parameter space, magnetohydrodynamical simulations of \citet{Bellomi2025}.

\citet{Bellomi2025} simulate a Perseus-like cluster, of similar halo mass and ICM density to our model (Section \ref{Section 2.1}), with the moving-mesh code AREPO. In their investigation, they consider both AGN- and merger-driven gas motions, and the relative contribution of each to the gas kinematics on small and large scales. Merger-driven motions are simulated through a sub-cluster infall, producing sloshing cold fronts in the ICM. Jet feedback is modelled as episodic, with energy injected continuously for 100~Myr, followed by a quiescent period of 30~Myr. Two separate (constant) jet power runs are considered, at $3\times 10^{37}$~W and $10^{38}$~W. A sloshing-only run neglects AGN feedback entirely, and an AGN-only run neglects the merger. Their resulting gas kinematics are then compared to the \citetalias{XRISM_Perseus} observations.

In their investigation, \citet{Bellomi2025} found that the central velocity dispersion observed by \citetalias{XRISM_Perseus} requires the higher of their two jet powers, $10^{38}$~W. This is consistent with the range of jet powers predicted by our model to match the central NTP fraction,\footnote{\citet{Bellomi2025} compare with the \citetalias{XRISM_Perseus} velocity dispersions alone, without the bulk velocity term; matching these instead, our model requires $Q_\mathrm{jet}\simeq$~(8-11)~$\times 10^{37}$~W, which remains consistent with their results.} and supports our conclusion that Perseus' average two-sided cavity power, $8.7^{+2}_{-0.4} \times 10^{37}$~W, is a good lower limit approximation of Perseus' recent jet power. Furthermore, the fact that the lobes simulated by \citet{Bellomi2025} contain cosmic rays and magnetic fields, injected in comparable proportion to the lobe's thermal gas content, yet still reproduce the observed kinematics of Perseus at a similar jet power to ours, suggests that our assumption of non-relativistic lobe content (Section \ref{Section 2.3.1}) is unlikely to strongly affect our inferred jet powers.

The main difference between our results and those of \citet{Bellomi2025} lies in the jet outburst history: their continuous energy injection over 100~Myr, compared to our short active age of 2.8~Myr, represents more than an order of magnitude difference in total injected energy. The agreement between both approaches supports our finding that the jet power, rather than outburst duration, primarily drives the central NTP fraction. Their continuous jet activity effectively represents many stacked outbursts in our model, and may therefore capture the cumulative contribution of previous bubbles that we suggest could explain the elevated NTP fraction in the 20-55~kpc bin (see Section \ref{Section 3.4}). The interplay between AGN- and merger-driven gas kinematics in this region is further highlighted by their simulations, which show that sloshing can displace bubbles anisotropically in the core; this is beyond the scope of our spherically symmetric model, but motivates our use of a radially-averaged heating profile. Outside the central 100~kpc, \citet{Bellomi2025} find that the AGN imprint is negligible, and that merger-driven gas motions are required to reproduce the larger scale \citetalias{XRISM_Perseus} observations, consistent with our results.

\section{Conclusions}\label{Section 4}

In this work, we developed a semi-analytical framework to calculate the non-thermal pressure (NTP) fraction induced in the Perseus cluster due to both gravitational and AGN processes. In the halo outskirts, where merger and accretion-driven gas motions dominate, we constrained the NTP fraction by calibrating Perseus' gas fraction to be within a range of plausible values. In the halo core, where AGN feedback is important, we modelled heating from i) the jet, as evolved by RAiSE, and the subsequent shock heating and infall of gas within the volume interior to its bow shock, and ii) the buoyantly rising under-dense lobe material, i.e. the bubble, displacing and heating gas further out in the intracluster medium. We ran this AGN model using observational inferences for the jet power and active age of Perseus' inner N and S cavities, which we then averaged as a two-sided outburst. We also investigated the changes to our results when using a broader distribution of jet powers and active ages, as an estimate for Perseus' possible recent outburst history. Our key findings are summarised below.

\begin{itemize}
    \item Gravitationally-induced NTP, driven by mergers and accretion, reproduces the NTP fractions observed by \citetalias{XRISM_Perseus} in the two outer bins, in the region 133-258~kpc, as well as the minimum NTP fraction in the 55-94~kpc bin, which corresponds to the floor of this profile.

    \item AGN-induced NTP, simulating jet and bubble feedback, can reproduce the NTP fractions observed by \citetalias{XRISM_Perseus} within the central 55~kpc, for particular jet outburst powers, active ages and bubble ablation rates. The range of jet powers that matches the central 20~kpc observation is consistent with those favoured by tailored hydrodynamical simulations of Perseus \citep{Bellomi2025}.

    \item The NTP fraction induced by Perseus' average two-sided outburst (using the inner N and S cavities, with an active age of 2.8~Myr and an average jet power of $8.7^{+2}_{-0.4}\times 10^{37}$~W) is consistent with the \citetalias{XRISM_Perseus} observations in the central 20~kpc for our fiducial ablation rate. However, insufficient NTP is transported into the 20-55~kpc bin, by an amount comparable to the systematic uncertainty in the ablation rate.

    \item The kinetic energy coupling efficiency of Perseus' inner cavity outbursts, i.e. the fraction of total mechanical jet energy converted to total kinetic energy in the intracluster medium, is on average 11-13$\%$. This prediction is in excellent agreement with hydrodynamical simulations of the jet--ICM interaction \citep{BourneSijacki2017, Bourne2021, Maragkakis2026}.

    \item Cold fronts in Perseus' intracluster medium, coinciding with the 20-55~kpc and 94-133~kpc bins observed by \citetalias{XRISM_Perseus}, are a possible explanation for why the observed NTP fractions in these regions are elevated when compared to our model.

    \item The jet power of Perseus' recent outbursts is the main driver of the NTP fraction in its core; variability in the active age of outbursts has comparably little impact. This is consistent with hydrodynamical simulations of Perseus-like clusters, in which AGN jets drive the central enhancement of the velocity dispersion \citep{Bellomi2025, LiYang2026}, and in which a jet power comparable to ours reproduces this enhancement despite a much longer outburst duration \citep{Bellomi2025}.

    \item Higher-powered outbursts in Perseus' very recent AGN history are unlikely to have occurred, as they would have left a signature on the NTP fraction in the central 20~kpc.

    \item Higher-powered outbursts in Perseus' more distant AGN past, consistent with the jet power variability predicted by chaotic cold accretion, could explain the NTP fraction observed by \citetalias{XRISM_Perseus} in the 20-55~kpc bin, when they deposit energy as buoyantly rising bubbles (i.e. today's ghost cavities).

\end{itemize}

In summary, we have shown that gravitational and AGN processes, when combined, explain the observed NTP fractions of Perseus, except at the locations of its sloshing cold fronts. Our work suggests that the central NTP fraction of clusters encodes information about the power of their recent jet outbursts, on scales currently observable by XRISM.

In future work, we plan to apply our AGN model to other observed radio galaxies with resolved jets. By using parameter inversion with RAiSE to deduce the jet power and active age of radio sources, we will run our AGN model and determine the central NTP fractions and kinetic energy coupling efficiencies of more clusters. This will allow us to investigate whether a cluster's central NTP fraction correlates with radio luminosity, jet morphology and other proxies of AGN activity. We hope that our work will continue to be complemented by XRISM observations of other AGN clusters, allowing us to compare the predicted NTP fractions to precision X-ray observations. This will enable us to potentially constrain the jet outburst histories of other active clusters.

\begin{acknowledgements}
       AS acknowledges the support of the Australian Government Research Training Program Fees Offset; the Bruce and Betty Green Postgraduate Research Scholarship; and The University Club of Western Australia Research Travel Scholarship. M.A.B. is supported by a UKRI Stephen Hawking Fellowship (EP/X04257X/1). CP and SS acknowledge support from the ARC through project DP240102970. We thank Connor Bottrell, Nicole Thomas and Patrick Yates-Jones for their helpful insights. We acknowledge the use of ChatGPT to improve the clarity and style of writing. No scientific content or interpretation has been generated by AI tools. 
\end{acknowledgements}

\section*{Data Availability}

The Python code for the AGN heating model is available at:\\
https://github.com/andrew-sullivan-2022/AGN\_Heating\_Model

\bibliographystyle{paslike}
\bibliography{example.bib} 

\end{document}